\documentclass[11pt,letterpaper]{article}
\usepackage[utf8]{inputenc}
\usepackage[T1]{fontenc}
\usepackage{lmodern}
\usepackage[letterpaper,margin=0.84in]{geometry}
\usepackage{amsmath,amssymb}
\usepackage{graphicx,booktabs,array,pdflscape,adjustbox}
\usepackage{microtype}
\usepackage[font=small,labelfont=bf]{caption}
\usepackage[hidelinks]{hyperref}
\usepackage{url}
\usepackage{placeins,float}
\hypersetup{pdftitle={From Multi-Domain to Canted Single-Domain States for Efficient GHz Operation: Exchange Bias in Magnetoelectric Antennas},pdfauthor={Prasanth Velvaluri; Bin Luo; Florian Gossing; Erik Mackensen; Isabel Martos-Repath; Seyed Mahdi Seyed Abrishami; Mohan Sanghadasa; Dirk Meyners; Jeffrey McCord; Nian-Xiang Sun}}
\title{\Large\bfseries From Multi-Domain to Canted Single-Domain States for Efficient GHz Operation: Exchange Bias in Magnetoelectric Antennas}
\author{\normalsize Prasanth Velvaluri$^{1,2,*}$, Bin Luo$^{1,3,*}$, Florian Gossing$^{4}$, Erik Mackensen$^{4}$,\\
\normalsize Isabel Martos-Repath$^{1}$, Seyed Mahdi Seyed Abrishami$^{1}$, Mohan Sanghadasa$^{5}$,\\
\normalsize Dirk Meyners$^{4}$, Jeffrey McCord$^{4}$, Nian-Xiang Sun$^{1,3,6}$}
\date{}
\begin{document}
\maketitle
\vspace{-1.7em}
\begin{center}\footnotesize
$^{1}$Department of Electrical and Computer Engineering, Northeastern University, Boston, USA\\
$^{2}$Department of Microsystem Engineering (IMTEK), IMBIT//Neuro Probes, BrainLinks-BrainTools, University of Freiburg, Freiburg, Germany\\
$^{3}$Quantum Materials and Sensing Institute (QMSI), Northeastern University, Burlington, USA\\
$^{4}$Department of Material Science, Kiel University, Kiel, Germany\\
$^{5}$DEVCOM Aviation \& Missile Center, U.S. Army Combat Capabilities Development Command, Huntsville, USA\\
$^{6}$Department of Physics, Northeastern University, Boston, USA\\[3pt]
$^{*}$Prasanth Velvaluri and Bin Luo contributed equally to this work (co-first authors).\\
Correspondence: Nian-Xiang Sun (\href{mailto:n.sun@northeastern.edu}{n.sun@northeastern.edu}).
\end{center}
\begin{abstract}
Magnetoelectric (ME) antennas radiate at acoustic rather than
electromagnetic resonance, which shrinks them by up to five orders of
magnitude, yet their coupling, quality factor and gain have improved
only incrementally. Stress after device release drives the
magnetostrictive layer into multidomain states, and its self-biased
ferromagnetic resonance (FMR) lies far below the gigahertz acoustic
resonance. Here, exchange bias is introduced into thin-film bulk
acoustic resonator ME antennas for the first time and shown to set the
magnetic domain state that governs their coupling and loss. MnIr pinning
raises the self-biased FMR of FeGaB stacks from 1.85 to 2.70 GHz, next
to the 2.57 GHz acoustic resonance, at only 7\% higher Gilbert damping,
and magneto-optic Kerr imaging shows a canted single-domain state in
released resonators. Across 52 exchange-biased and non-exchange-biased
antennas with five anchor widths, the effective electromechanical
coupling rises by more than an order of magnitude (11--18\% versus below
1.5\%), the mechanical quality factor doubles at wide anchors, and the
radiation gain increases by 2--4 dB with 22\% less magnetostrictive
material. The coupling and quality-factor product exceeds that of
reported ME resonators sixfold, establishing exchange bias as a
materials design parameter for bias-free, miniaturized gigahertz ME
antennas.

\end{abstract}
\medskip
\section{Introduction}\label{introduction}

Antennas are indispensable components in modern technologies such as
mobile communication systems,\textsuperscript{1} Internet-of-Things
(IoT) devices,\textsuperscript{2,3} and active medical
implants.\textsuperscript{4--6} Conventional telemetry antennas operate
at electromagnetic resonance and are therefore relatively large, which
limits their miniaturization and makes them susceptible to ground-plane
effects when integrated on planar conductive substrates. In contrast,
strain-mediated magnetoelectric (ME) antennas operate at acoustic
resonance, enabling miniaturization by up to five orders of magnitude at
the same resonant frequency.\textsuperscript{7} Their intrinsic immunity
to ground-plane effects further enhances transmission efficiency, making
them highly attractive for space-constrained and embedded
applications.\textsuperscript{8}

Over the past decade, a wide range of ME antenna architectures and
applications have been explored.\textsuperscript{7--11} Early
implementations relied on partially released thin-film bulk acoustic
resonators (FBARs),\textsuperscript{11} whereas more recent solidly
mounted resonators (SMRs) have provided improved mechanical robustness
and device reproducibility.\textsuperscript{9} Beyond their use as
antennas, ME devices have also been demonstrated as multifunctional
systems capable of magnetic field sensing and energy
harvesting.\textsuperscript{10} Despite these advances, ME antenna
performance remains constrained by the quality of the functional
materials, particularly the piezoelectric and magnetostrictive layers,
as well as by geometrical parameters such as anchor width and resonator
configuration. Even with low-loss piezoelectric
films\textsuperscript{12} and magnetostrictive alloys exhibiting high
piezomagnetic coefficients,\textsuperscript{13} key performance metrics,
including the electromechanical coupling coefficient, quality factor,
and radiation gain, have shown only incremental improvements within
comparable FBAR-based thin-film ME antennas.\textsuperscript{14}

On the other hand, interface engineering using exchange bias has emerged
as a promising approach to addressing similar limitations. Exchange bias
is an interfacial magnetic interaction between ferromagnetic and
antiferromagnetic materials that induces a well-defined unidirectional
magnetic anisotropy, resulting in a shifted hysteresis
loop.\textsuperscript{15} In ME magnetic field sensors and energy
harvesters, exchange bias has been shown to align magnetic domains,
suppress domain wall motion, and reduce magnetic noise, enabling
enhanced sensitivity and bias-free operation.\textsuperscript{16--24}
Despite these extensive studies on exchange-biased magnetostrictive
materials, the influence of exchange bias on radio-frequency (RF) ME
antenna performance has not been systematically investigated.

Moreover, RF ME antennas operate under fundamentally different
conditions than the ME magnetometers operating well below their
ferromagnetic resonance frequency (FMR).\textsuperscript{15,19} At GHz
frequencies, magnetic damping, dynamic magnetization and domain
behavior, and the FMR linewidth play a critical role in determining
radiation efficiency, bandwidth, and overall antenna performance. While
exchange bias can introduce additional intrinsic damping due to
interfacial coupling,\textsuperscript{24} it simultaneously stabilizes
the magnetic configuration by promoting single-domain behavior and
suppressing domain wall motion. This reduction in extrinsic loss
mechanisms and improved coherence of magnetization dynamics can lead to
a lower effective magnetic loss at the device level. Such domain and
anisotropy stabilization is therefore expected to enhance the quality
factor and radiation efficiency of ME antennas. However, ME antennas
based on exchange bias have not yet been demonstrated at GHz
frequencies, and the interplay between intrinsic damping and extrinsic
loss suppression remains unvalidated in these systems.

Here, exchange bias is introduced into GHz FBAR ME antennas and shown to
address both limitations of the magnetostrictive layer, its domain state
and its resonance position, at the level of the magnetic material. MnIr
beneath each FeGaB layer adds a unidirectional anisotropy that raises
the self-biased FMR frequency from 1.85 to 2.70 GHz, next to the 2.57
GHz acoustic resonance, at the cost of only a 7\% increase in Gilbert
damping, and that holds the released magnetostrictive film in a canted
single-domain state instead of the stress-driven multidomain state of
conventional FeGaB/SiO\textsubscript{2} stacks. The effect on device
performance is evaluated statistically on 52 exchange-biased (EB) and
non-exchange-biased (NEB) antennas, with the anchor width varied from 10
to 60 \emph{\ensuremath{\mu}}m to examine how antenna geometry interacts with exchange
bias. Across this ensemble, the change in magnetic state strengthens the
electromechanical transduction of the resonator, raising the effective
electromechanical coupling by more than an order of magnitude and
doubling the quality factor at 40 and 60 \emph{\ensuremath{\mu}}m anchors, and
increases the radiation gain by 2--4 dB at every anchor width with 22\%
less magnetostrictive material. By linking an interfacial magnetic
effect to antenna-level performance through broadband FMR, magneto-optic
Kerr effect (MOKE) domain imaging and device statistics, this work
identifies exchange bias as a materials design parameter for efficient,
bias-free and miniaturized GHz ME antennas.

\par\noindent\begin{minipage}{\linewidth}
\setlength{\parskip}{0.35em}\setlength{\parindent}{1.4em}
\section{Results and Discussion}\label{results-and-discussion}

\subsection{Hysteresis and ferromagnetic resonance of NEB and EB magnetic stacks}\label{hysteresis-and-ferromagnetic-resonance-of-neb-and-eb-magnetic-stacks}

\textbf{Figure 1a} shows the vibrating sample magnetometry (VSM)
hysteresis loops of the NEB and EB magnetic layer stacks deposited on Si
sample die. The NEB stack follows a previously reported laminated
FeGaB/SiO\textsubscript{2} design that reduces eddy current
loss.\textsuperscript{11} For the EB stack (\textbf{Section 4.1}), an
optimized exchange-bias period with a 60 nm FeGaB layer was repeated
seven times to keep the total thickness, and therefore the acoustic
resonance frequency, close to that of the NEB.

\begin{figure}[H]
\centering
\includegraphics[width=0.94\linewidth,height=0.56\textheight,keepaspectratio]{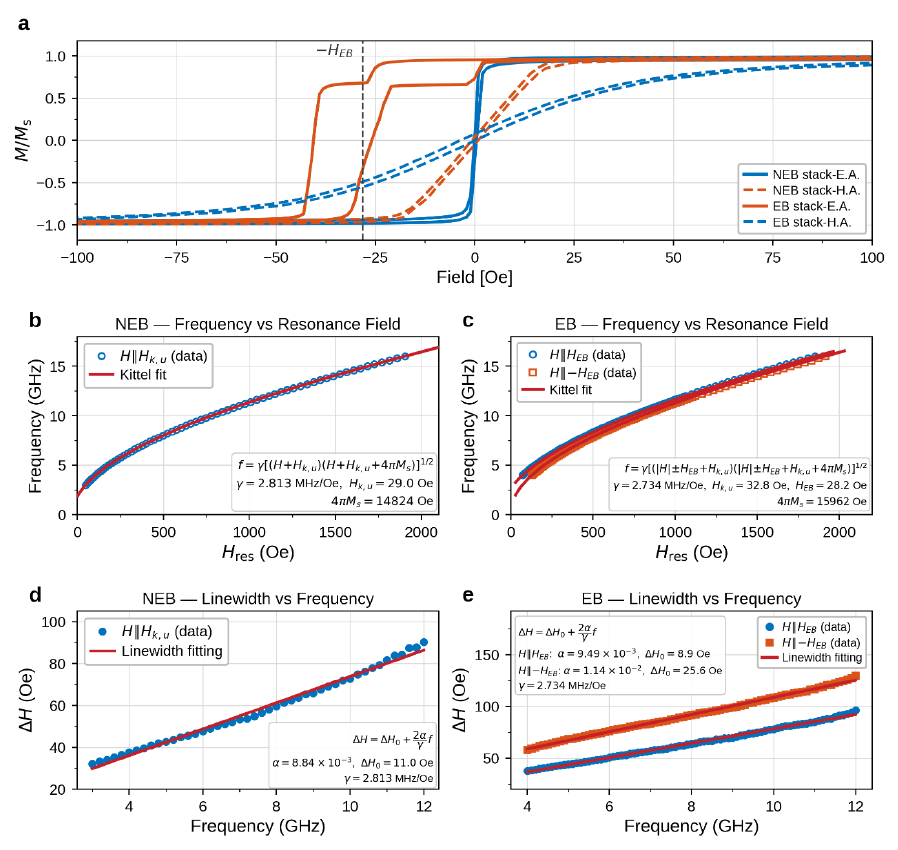}
\caption*{\textbf{Figure 1. Magnetic properties of non-exchange-bias (NEB) and exchange-bias (EB) magnetic stacks for ME antennas.} (a) VSM hysteresis loops of the NEB and EB stacks. The EB stack comprises seven exchange-biased FeGaB layers, of which two switch at a distinct field while the remaining five switch collectively, resulting in a significantly enhanced total anisotropy field (\emph{H}\textsubscript{k,eff}). (b, c) FMR response of the NEB and EB stacks as a function of bias field applied along uniaxial anisotropy (\emph{H}\textsubscript{k,u}), respectively. The EB response is strongly direction-dependent (+\emph{H} vs \ensuremath{-}\emph{H} branches), which shifts the curves horizontally for a given frequency. (d, e) show the linewidth as a function of FMR frequency for both NEB and EB films, respectively. The EB film demonstrates a moderate enhancement of \emph{\ensuremath{\alpha}} by 7--29\%.}
\end{figure}
\end{minipage}\par\medskip

The easy-axis hysteresis loop of the EB stack shows the expected shift
along the magnetic field due to exchange bias. The seven layers reverse
in two steps, with two layers switching independently and the remaining
five collectively, which is attributed to magnetostatic coupling across
the stack. All seven layers are aligned parallel at zero bias field,
confirming that the magnetic annealing process established the intended
magnetic configuration, with no layer pinned in the opposite direction.
The NEB stack shows the expected soft magnetic behavior, with an
effective anisotropy field set entirely by the uniaxial anisotropy
(\emph{H}\textsubscript{k,u} = 17 Oe). The EB stack adds a
unidirectional exchange-bias field (\emph{H}\textsubscript{EB} = 29 Oe)
on top of this uniaxial term, raising the total effective anisotropy
field to \emph{H}\textsubscript{k,u} + \emph{H}\textsubscript{EB} = 46
Oe, and the coercivity increases from 0.1 Oe to 7 Oe.

Exchange-biased magnetoelectrics are well established in
Fe-CoSiB\textsuperscript{16--18,20} and FeGa\textsuperscript{25} based
systems, whereas exchange bias in FeGaB has been reported only for
electric-field-controlled switching, with \emph{H}\textsubscript{EB} =
48 Oe in an FeMn (15 nm)/NiFe (2 nm)/FeGaB (14 nm)
heterostructure.\textsuperscript{26} The present MnIr (12 nm)/FeGaB (60
nm) stack gives \emph{H}\textsubscript{EB} = 29 Oe and an interfacial
exchange energy density \emph{J}\textsubscript{EB} = 188
\emph{\ensuremath{\mu}}J/m\textsuperscript{2}, comparable to other MnIr/ferromagnet
thin film systems.\textsuperscript{15} Because the exchange bias field
in FeGaB depends strongly on the antiferromagnet, the interfacial
exchange strength and the FeGaB thickness, the stack was designed to
give a stable, well-defined zero-field state while retaining magnetic
responsiveness for antenna operation (\textbf{Supporting Information
S1}).

A central requirement for self-biased magnetoelectric (ME) coupling is a
large ferromagnetic resonance (FMR) frequency at zero applied field,
\emph{f}\textsubscript{0}, which sets the operating point of ME antennas
and sensors without an external bias magnet. Because
\emph{f}\textsubscript{0} scales with the total effective anisotropy
field \emph{H}\textsubscript{k,eff} following \emph{f}\textsubscript{0}
= \emph{\ensuremath{\gamma}}{[}\emph{H\textsubscript{k,eff}}(\emph{H\textsubscript{k,eff}}
+4\emph{\ensuremath{\pi}M\textsubscript{s}}){]}\textsuperscript{1\emph{/}2}, exchange
bias offers a direct route to raising \emph{f}\textsubscript{0} by
adding \emph{H}\textsubscript{EB} to the uniaxial anisotropy
\emph{H}\textsubscript{k,u}.\textsuperscript{24}

Broadband FMR measurements on the NEB and EB stacks were performed to
quantify this enhancement and its effect on spin relaxation.

\textbf{Figure 1b} shows the resonance field \emph{H}\textsubscript{res}
as a function of frequency for the NEB stack with the applied field
along the uniaxial anisotropy axis (\emph{H} \ensuremath{\parallel}
\emph{H}\textsubscript{k,u}). The Kittel fit (\textbf{Section 4.2})
yields \emph{\ensuremath{\gamma}} = 2.813 MHz Oe\textsuperscript{\ensuremath{-}1},
\emph{H}\textsubscript{k,u} = 29 Oe, and 4\emph{\ensuremath{\pi}M}\textsubscript{s} =
14.824 kG (\emph{M}\textsubscript{s} = 1180 emu cm\textsuperscript{\ensuremath{-}3})
over 4--16 GHz, so the NEB stack supports a self-biased FMR frequency of
only \emph{f}\textsubscript{0} = 1.85 GHz, limited by modest uniaxial
anisotropy alone.

\textbf{Figure 1c} presents the FMR curves for the EB stack measured
under bidirectional sweeps, with the field applied parallel (\emph{H} \ensuremath{\parallel}
\emph{H}\textsubscript{EB}) and anti-parallel (\emph{H}
\ensuremath{\parallel}\ensuremath{-}\emph{H}\textsubscript{EB}) to the exchange bias direction. At a given
frequency, the \emph{H} \ensuremath{\parallel}\emph{H}\textsubscript{EB} branch exhibits a
lower \emph{H}\textsubscript{res} than the anti-parallel branch,
directly reflecting the additive or subtractive contribution of the
exchange bias field. A joint two-branch Kittel fit with shared \emph{\ensuremath{\gamma}},
\emph{H}\textsubscript{k,u} and 4\emph{\ensuremath{\pi}M}\textsubscript{s} yields
\emph{\ensuremath{\gamma}} = 2.734 MHz Oe\textsuperscript{\ensuremath{-}1}, \emph{H}\textsubscript{k,u}
= 32.8 Oe, \emph{H}\textsubscript{EB} = 28.2 Oe and
4\emph{\ensuremath{\pi}M}\textsubscript{s} = 15.962 kG. The FMR value of
\emph{H}\textsubscript{EB} agrees with the VSM value of 29 Oe within
3\%, confirming a sufficiently thick AFM layer for stable unidirectional
pinning dominated by thermally stable frozen
spins.\textsuperscript{24,27} Along the pinning direction, the effective
anisotropy field becomes \emph{H}\textsubscript{k,eff} =
\emph{H}\textsubscript{EB} + \emph{H}\textsubscript{k,u} = 61.0 Oe, and
the zero-field FMR frequency rises to \emph{f}\textsubscript{0} = 2.70
GHz, a 46\% enhancement over the NEB. This upshift is achieved through
exchange bias alone, without an external magnetic field, which makes the
EB stack suited for self-biased ME antennas operating in the GHz range.

The FMR-derived \emph{H}\textsubscript{k,u} values exceed the VSM values
for both stacks (29 versus 17 Oe for NEB, 32.8 versus 17 Oe for EB)
because FMR senses the local restoring force at the equilibrium
magnetization direction, whereas VSM averages over domain and grain
misalignments.\textsuperscript{24,28} The slightly higher dynamic
\emph{H}\textsubscript{k,u} of the EB stack (32.8 versus 29.0 Oe) is
attributed to rotatable anisotropy from partially pinned interfacial
antiferromagnetic spins, a contribution that only dynamic methods such
as FMR detect and that remains invisible to static
magnetometry.\textsuperscript{26,27}

The linear fit of the frequency-dependent FMR linewidth \ensuremath{\Delta}\emph{H} of the
NEB stack (\textbf{Figure 1d}) yields a Gilbert damping constant
\emph{\ensuremath{\alpha}} = 8.84 \ensuremath{\times} 10\textsuperscript{\ensuremath{-}3} and an inhomogeneous linewidth
\ensuremath{\Delta}\emph{H}\textsubscript{0} = 11.0 Oe. More remarkably, the EB stack
shows a pronounced directional asymmetry in its spin relaxation
(\textbf{Figure 1e}), a direct dynamic signature of the pinned
exchange-bias interface. Along the pinning direction (\emph{H} \ensuremath{\parallel}
\emph{H}\textsubscript{EB}) it gives \emph{\ensuremath{\alpha}} = 9.49 \ensuremath{\times}
10\textsuperscript{\ensuremath{-}3} and \ensuremath{\Delta}\emph{H}\textsubscript{0} = 8.9 Oe, whereas
against it (\emph{H} \ensuremath{\parallel}\ensuremath{-}\emph{H}\textsubscript{EB}) it gives \emph{\ensuremath{\alpha}} =
1.14 \ensuremath{\times} 10\textsuperscript{\ensuremath{-}2} and \ensuremath{\Delta}\emph{H}\textsubscript{0} = 25.6 Oe.
The moderate 7--29\% increase in \emph{\ensuremath{\alpha}} relative to the NEB is
consistent with two-magnon-scattering-like contributions from
interfacial spin disorder.\textsuperscript{28--32} The additional
increase against the pinning direction arises from the frustrated
magnetic configuration during anti-parallel reversal, which promotes
two-magnon scattering and angular-momentum transfer to the AFM
layer,\textsuperscript{33,34} and the near-threefold increase in
\ensuremath{\Delta}\emph{H}\textsubscript{0} shows that this reversal proceeds through a
spatially inhomogeneous, multidomain state.

Along the operating direction, the EB stack therefore combines a lower
\ensuremath{\Delta}\emph{H}\textsubscript{0} and only a 7\% higher \emph{\ensuremath{\alpha}} than the NEB,
maintaining the spin coherence needed for efficient magnetoelastic
transduction. Taken together, exchange bias serves a dual function: it
shifts the self-biased FMR frequency from 1.85 to 2.70 GHz through the
additive unidirectional anisotropy field, and it stabilizes a low-loss
magnetic ground state along the bias direction that is conducive to
strong ME coupling. Similar exchange-bias-induced increases in
anisotropy field and resonance frequency have been reported in
FeNi/FeMn,\textsuperscript{35} MnIr/NiFe\textsuperscript{24} and
MnIr/FeCo\textsuperscript{36} multilayers, and a high self-biased
resonance frequency with low damping at the operating orientation makes
the EB stack a promising platform for bias-free, miniaturized ME
antennas and sensors in the low-GHz band.\textsuperscript{25,26} These
broadband FMR data were obtained on unpatterned stacks, and the magnetic
state of the released resonators is resolved by MOKE imaging in
\textbf{Section 2.3}.

\par\noindent\begin{minipage}{\linewidth}
\setlength{\parskip}{0.35em}\setlength{\parindent}{1.4em}
\subsection{Fabrication, topography and stress analysis of ME antennas}\label{fabrication-topography-and-stress-analysis-of-me-antennas}

The fabrication of the ME antennas was done using microsystem technology
(\textbf{Figure 2a}). The design of the resonator is as shown in the
exploded view in \textbf{Figure 2b}. The active part of the ME antenna
consists of a 200 \emph{\ensuremath{\mu}}m diameter disc suspended with anchors,
consisting of piezoelectric and magnetic bilayers.

\begin{figure}[H]
\centering
\includegraphics[width=0.96\linewidth,height=0.43\textheight,keepaspectratio]{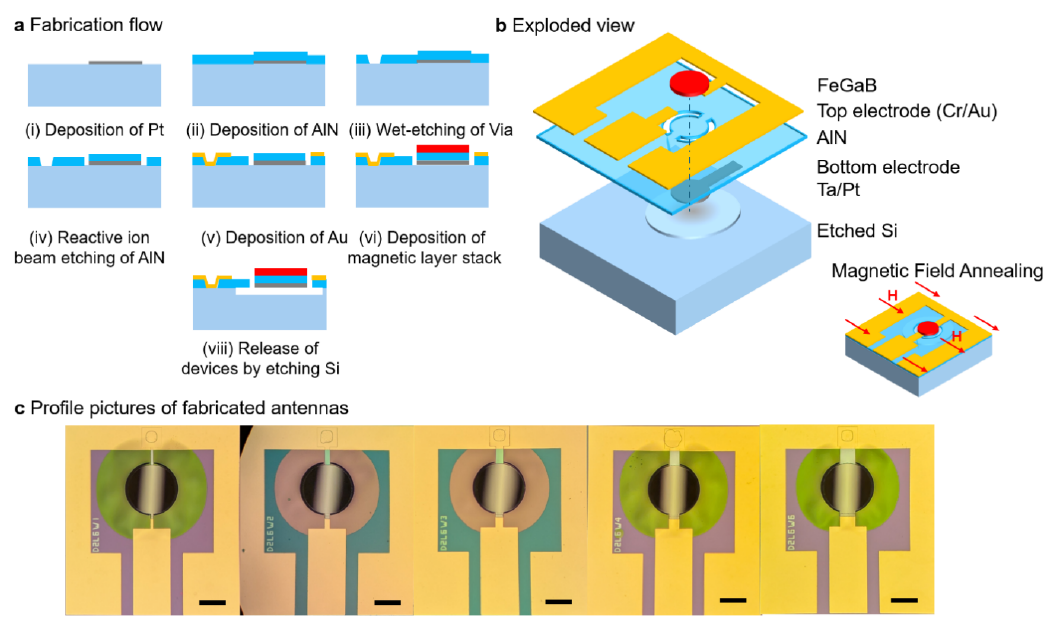}
\caption*{\textbf{Figure 2. Design and fabrication of ME antennas.} (a) Fabrication workflow of antennas using standard microsystem technology. (b) Exploded schematic of the antenna structure, illustrating the individually patterned functional layers. The inset shows the magnetic field direction (perpendicular to anchors) used for field annealing. (c) Profile pictures of the as-fabricated devices with resonator anchor widths of 10, 20, 30, 40, and 60 \emph{\ensuremath{\mu}}m; scale bar: 100 \emph{\ensuremath{\mu}}m.}
\end{figure}
\end{minipage}\par\medskip

Two different
magnetic stacks were investigated. The first, similar to the previously
investigated conventional ME antennas, consisted of simple FeGaB layers
sandwiched between SiO\textsubscript{2},\textsuperscript{11} referred to
as the NEB antenna. The second is a new EB stack consisting of seven
individual layer units, details in \textbf{Section 4.1}, referred to as
EB antennas. Both NEB and EB antennas were annealed in a DC magnetic
field perpendicular to the anchors (\textbf{Figure 2b}, inset) to set
the uniaxial anisotropy and, for the EB stack, the unidirectional
anisotropy direction. The optical images of the fabricated device are
shown in \textbf{Figure 2c}. Antennas of varying anchor widths (10
\emph{\ensuremath{\mu}}m, 20 \emph{\ensuremath{\mu}}m, 30 \emph{\ensuremath{\mu}}m, 40 \emph{\ensuremath{\mu}}m, and 60 \emph{\ensuremath{\mu}}m)
were investigated to understand the influence of device design, and for
each width at least 5 devices were fabricated. The number of devices
showing a clear electromechanical resonance is listed per width in
Supporting Information Tables S1 and S2 and totals 52, and these form
the statistical ensemble analyzed below.

\par\noindent\begin{minipage}{\linewidth}
\setlength{\parskip}{0.35em}\setlength{\parindent}{1.4em}
\textbf{Figure 3a} shows a topographic analysis of a sample antenna
(\textbf{Section 4.3}). After release, the stress in the resonators
based on piezoelectric and magnetic layer stack relaxes, causing
significant upward bending of the antenna (seen also in the optical
images in \textbf{Figure 2c}). A derived topographic curve showing an
upward bending of the wings of the antenna by approximately 25 \emph{\ensuremath{\mu}}m
to 30 \emph{\ensuremath{\mu}}m is shown in \textbf{Figure 3b}. Overall, the general
topography is independent of the magnetic layer stacks. An average
curvature magnitude of \textbar{}\emph{\ensuremath{\kappa}}\textbar{} = 4.4
mm\textsuperscript{\ensuremath{-}1} for NEB and 5.1 mm\textsuperscript{\ensuremath{-}1} for EB
antennas is calculated. The bending and related strain significantly
impact the magnetic properties, particularly the effective anisotropy,
magnetization alignment, and magnetic domain configurations of the
multilayer stacks (\textbf{Section 2.3}).

\begin{figure}[H]
\centering
\includegraphics[width=0.97\linewidth,height=0.50\textheight,keepaspectratio]{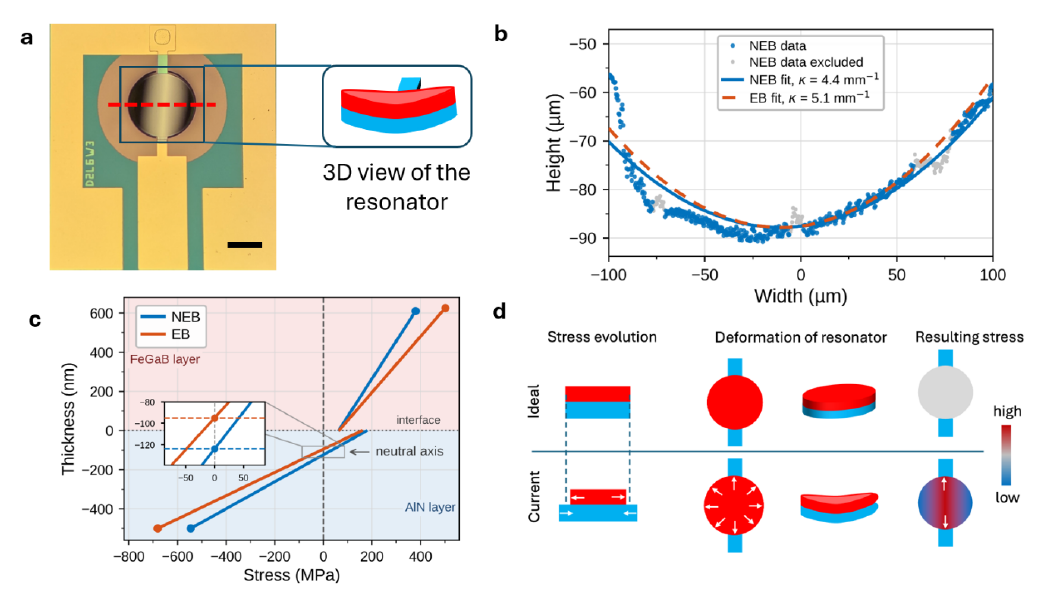}
\caption*{\textbf{Figure 3. Topography and stress analysis of non-exchange-bias (NEB) and exchange-bias (EB) ME antennas.} (a) Optical microscopy image and a 3D view of the resonator. (b) Model topography map of the bent ME resonator. Curvature was measured for both NEB and EB devices. (c) Stress profiles of both FeGaB and AlN layers, and the neutral axis of NEB and EB antennas. (d) Stress evolution in the resonators. The FeGaB layer is under tensile stress, which causes it to bend upwards along the free edges (perpendicular to anchors). Such deformation results in stress relaxation, while along the anchors a strong tensile stress is built in the FeGaB layer.}
\end{figure}
\end{minipage}\par\medskip

A bilayer-based stress analysis was performed using the experimentally
measured curvature of the resonators (\textbf{Section 4.4}). The
resulting stress profiles for the NEB and EB antennas are shown in
\textbf{Figure 3c}. The calculated neutral axis (\emph{\ensuremath{\sigma}} = 0) is
located approximately 124 nm below the AlN/FeGaB interface for the NEB
devices and 95 nm below the interface for the EB devices, both within
the AlN layer. Consequently, the entire FeGaB layer experiences tensile
stress throughout its thickness. The average tensile stress of the FeGaB
is 232 MPa for the NEB antennas and 279 MPa for the EB antennas.

More importantly, the stress relaxation in the patterned resonator is
strongly direction-dependent rather than uniform. Because the free edges
perpendicular to the anchors are unconstrained, most of the residual
stress is relieved along this direction, whereas the anchored direction
remains mechanically constrained and retains a strong tensile stress in
the FeGaB layer (\textbf{Figure 3d}). Since the anchor has a finite
width, the residual stress near the central anchoring region is only
partially released.

As illustrated in \textbf{Figure 3d}, in contrast to an ideal
stress-free resonator, the fabricated resonators exhibit significant
stress within the layers, resulting in an upward bending of the free
edges, consistent with the experimentally observed curvature. The
idealized stress-free structure, in comparison, shows no deformation.

\par\noindent\begin{minipage}{\linewidth}
\setlength{\parskip}{0.35em}\setlength{\parindent}{1.4em}
\subsection{MOKE magnetic domain imaging of NEB and EB ME antennas}\label{moke-magnetic-domain-imaging-of-neb-and-eb-me-antennas}

In-situ MOKE magnetometry and microscopy of the released antennas
(\textbf{Section 4.3}) reveal a multidomain state in the NEB stack
(\textbf{Figure 4a}) and a predominantly single-domain state in the EB
stack (\textbf{Figure 4d}).

\begin{figure}[H]
\centering
\includegraphics[width=0.93\linewidth,height=0.58\textheight,keepaspectratio]{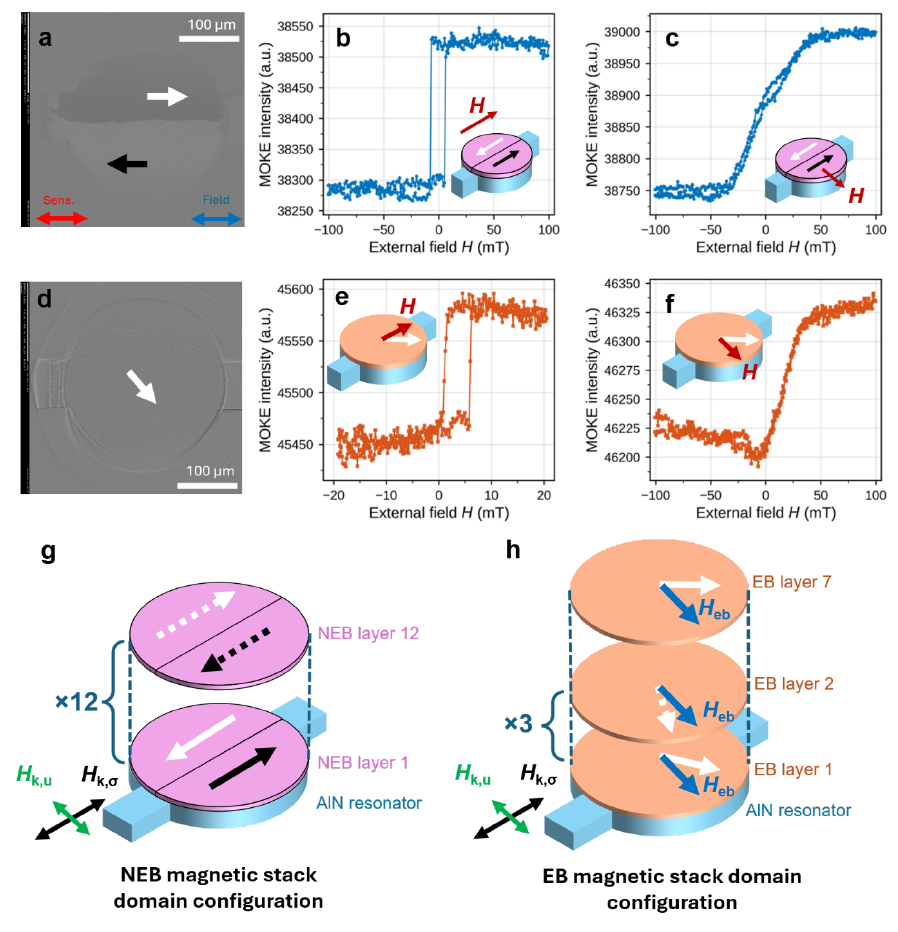}
\caption*{\textbf{Figure 4. MOKE imaging and magnetic domain analysis of NEB and EB antenna.} (a, d) Magnetic ground domain states after demagnetization along the antenna anchor axis. (b, e) Loops showing anisotropy parallel to the antenna anchor axis. (c, f) Loops showing anisotropy perpendicular to the antenna anchor axis. (g, h) Magnetic domain model for layer magnetization (top for stack 1 and bottom for stack 2).}
\end{figure}
\end{minipage}\par\medskip

In the NEB devices, the magneto-optical contrast and the alignment of
the domains indicate that the magnetic anisotropy and the magnetization
have rotated away from the direction induced during growth and
annealing. In-situ MOKE magnetometry confirms this rotation, with
well-defined easy- and hard-axis loops oriented parallel and
perpendicular to the antenna anchor, respectively (\textbf{Figure 4b \&
c}). The corresponding magnetization directions inferred from the domain
contrast are marked in \textbf{Figure 4a}. The rotation is driven by the
stress-induced bending of the antenna after release. The bilayer
analysis gives a thickness-averaged tensile stress of \ensuremath{\sim}232 MPa in the
NEB FeGaB layer (\textbf{Section 4.4}), and with the magnetostriction
coefficient of FeGaB (\emph{\ensuremath{\lambda}\textsubscript{s}} = 70 ppm) the
magnetoelastic anisotropy energy density becomes

\begin{equation*}
K_{\mathrm{me}}=2.4\times10^4\ \mathrm{J/m^3},
\end{equation*}

more than an order of magnitude larger than the uniaxial magnetic
anisotropy energy density

\begin{equation*}
K_{\mathrm{u}}=1.06\times10^3\ \mathrm{J/m^3}.
\end{equation*}

The stress-induced magnetoelastic anisotropy therefore overcomes the
uniaxial anisotropy, in agreement with the observed domain rotation.

The EB antennas behave differently after release. Their FeGaB layers
carry an even larger average tensile stress (\ensuremath{\sim}279 MPa), corresponding to

\begin{equation*}
K_{\mathrm{me}}=2.9\times10^4\ \mathrm{J/m^3},
\end{equation*}

yet the magnetic response remains governed by exchange bias. The
effective magnetic anisotropy energy density of the EB stack, including
the uniaxial and exchange-bias contributions, is

\begin{equation*}
K_{\mathrm{eff}}=2.48\times10^3\ \mathrm{J/m^3}.
\end{equation*}

Although \emph{K}\textsubscript{me} exceeds \emph{K}\textsubscript{eff}
by an order of magnitude, the exchange-bias term holds the EB
magnetization in a canted state instead of a full
90\textsuperscript{\ensuremath{^{\circ}}}rotation, because the stress relaxes differently
along and across the anchor (\textbf{Section 2.2}), and the
unidirectional exchange term resists the rotation. The NEB film, which
lacks this term, rotates toward the stress axis, whereas the EB film
settles into the canted state observed by MOKE.

The canting varies through the thickness of the EB stack. The
through-thickness stress (66--492 MPa) is intrinsic to the laminated
structure, so each FeGaB lamination experiences a distinct local
magnetoelastic torque and a distinct local AFM pinning strength while
remaining magnetostatically coupled to its neighbors through stray
fields. Adjacent layers therefore relax to different, less rotated
equilibrium angles, and the stack forms a layer-wise canted
single-domain state set by the competition among stress-induced,
uniaxial and exchange-bias anisotropies.

The in-situ MOKE loops of the EB antennas support this picture, with
significant remanence for fields applied both parallel and perpendicular
to the antenna axis (\textbf{Figure 4e \& f}), as expected for a
single-domain configuration with a canted easy axis. \textbf{Figure 4d}
shows the resulting magnetization direction in the top FeGaB layer, and
\textbf{Figure 4g \& h} sketch the layer configurations of the two
stacks. In the NEB stack, magnetostatic coupling is expected to favor
alternating magnetization between adjacent FeGaB layers, whereas the
additional exchange-bias interaction in the EB stack aligns all layers
along canted directions. The orientation of the magnetization relative
to the anchor also sets the initial magnetoelastic torque. In the NEB
structures the magnetization lies predominantly parallel to the anchor
after release, which gives a comparatively small initial torque, whereas
the canted configuration of the EB devices generates a larger torque
under the same strain. This canted single-domain state is the magnetic
starting point for the stronger transduction and radiation of the EB
antennas shown below.

\par\noindent\begin{minipage}{\linewidth}
\setlength{\parskip}{0.35em}\setlength{\parindent}{1.4em}
\subsection{Representative S and Z parameter comparison for NEB and EB stacks}\label{representative-s-and-z-parameter-comparison-for-neb-and-eb-stacks}

To compare the electromechanical resonance and radiation characteristics
of the ME antennas, their RF responses were systematically
characterized. \textbf{Figure 5a} shows the input reflection coefficient
(\emph{S}\textsubscript{11}) and forward transmission
(\emph{S}\textsubscript{21}) of a representative NEB device, while
\textbf{Figure 5b} presents the corresponding results for an EB device.
Both antennas share an identical anchor width of 60 \emph{\ensuremath{\mu}}m. A
pronounced resonance dip in
\textbar{}\emph{S}\textsubscript{11}\textbar{} is observed at 2.605 GHz
for the NEB antenna, whereas the EB device exhibits a slightly
downshifted resonance at 2.575 GHz.

\begin{figure}[H]
\centering
\includegraphics[width=0.95\linewidth,height=0.54\textheight,keepaspectratio]{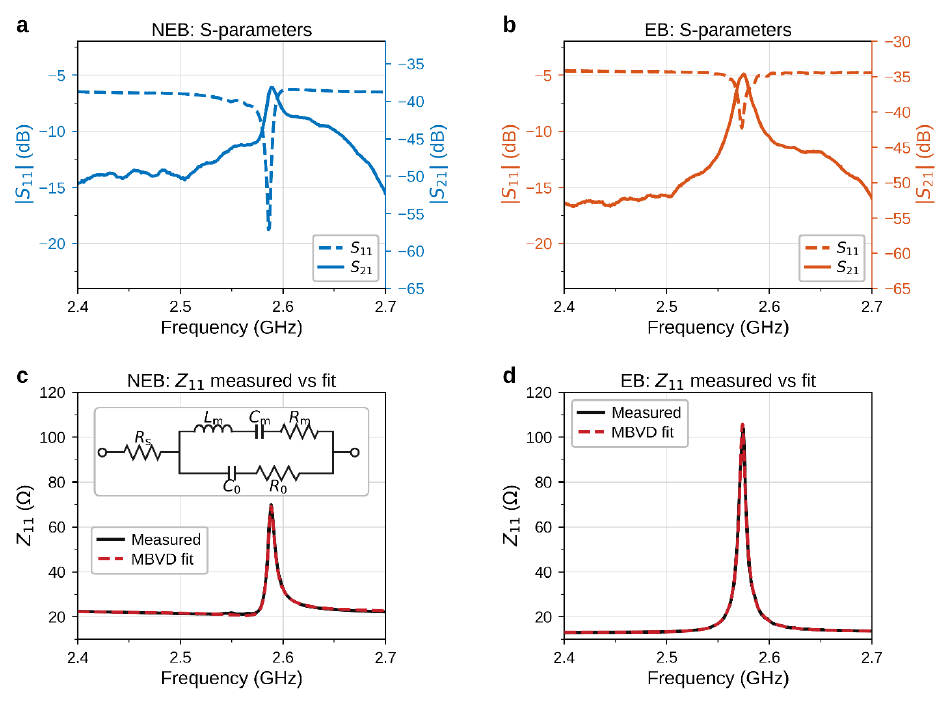}
\caption*{\textbf{Figure 5. Comparison of S parameters (S\textsubscript{11} and S\textsubscript{21} magnitude) and ME antenna input impedance magnitude Z\textsubscript{11} for NEB and EB antennas.} (a) NEB: S parameters. (b) EB: S parameters. (c) NEB: Z\textsubscript{11} and MBVD fitting. (d) EB: Z\textsubscript{11} and MBVD fitting.}
\end{figure}
\end{minipage}\par\medskip

This frequency reduction is
attributed to the modified mass loading and effective acoustic
wavelength arising from the increased total film thickness in the EB
stack (626 nm) compared to the NEB stack (610 nm). In comparison, the
self-biased FMR frequencies of the NEB and EB devices are 1.85 GHz and
2.7 GHz, respectively. For the NEB devices, the operational frequency is
well above the self-biased FMR, while for the EB devices, the
self-biased FMR frequency (2.7 GHz) is slightly higher than the
operational frequency (2.57 GHz). Because the effective permeability and
magnetoelastic response are strongly enhanced near ferromagnetic
resonance, the EB device operates in an intrinsically more favorable
transduction regime than the NEB device. Exchange bias therefore sets
both the canted single-domain state and the FMR position next to the
operating frequency, and the EB antennas benefit from the two at once.

Near the \emph{S}\textsubscript{11} dips, both devices show forward
transmission \emph{S}\textsubscript{21} peaks to the horn antenna,
suggesting that the ME antenna radiation originates from
electromechanical resonance and magnetoelectric
coupling.\textsuperscript{7--10} Notably, the resonance depth differs
markedly between the two devices. The NEB antenna exhibits a sharp
\textbar{}\emph{S}\textsubscript{11}\textbar{} minimum approaching \ensuremath{-}50
dB, while the EB antenna shows a substantially weaker dip of
approximately \ensuremath{-}10 dB at resonance. The shallower
\textbar S\textsubscript{11}\textbar{} minimum in the EB antenna
indicates poorer impedance matching and reduced RF power fed into the EB
ME antenna compared to the NEB device. Despite this, the EB stack
exhibits a higher S\textsubscript{21} peak of approximately --34 dB,
representing a \ensuremath{\sim}7 dB enhancement over the NEB antenna. The EB antenna
therefore converts the input RF energy into radiated power in free space
more effectively. The enhanced radiation efficiency arises from the
single-domain magnetic state and the self-biased ME coupling arising
from the modification of the total magnetic anisotropy field and
internal bias field via exchange bias observed in MOKE imaging, which
can modify the magnetoelastic interaction and improve electromechanical
coupling.\textsuperscript{19}

The input impedances of the NEB and EB antennas are shown in Figures 5c
and 5d. The EB antenna exhibits a lower background
\textbar{}\emph{Z}\textsubscript{11}\textbar{} of \ensuremath{\sim}15 \ensuremath{\Omega} compared to \ensuremath{\sim}20
\ensuremath{\Omega} for the NEB device, but a substantially higher impedance peak of \ensuremath{\sim}110
\ensuremath{\Omega}, nearly twice that of the NEB antenna (\ensuremath{\sim}58 \ensuremath{\Omega}). For the NEB antenna,
the \textbar{}\emph{S}\textsubscript{11}\textbar{} dip occurs at
\emph{Z}\textsubscript{11} \ensuremath{\approx} 54.35 \ensuremath{\Omega}, close to the 50 \ensuremath{\Omega} characteristic
impedance but away from the maximum impedance location, enabling
efficient RF power injection. In contrast, for the EB antenna, the
\textbar S\textsubscript{11}\textbar{} dip occurs near the maximum
\textbar{}\emph{Z}\textsubscript{11}\textbar, where the input impedance
reaches \ensuremath{\sim}96 \ensuremath{\Omega}. This pronounced impedance mismatch accounts for the
larger \textbar{}\emph{S}\textsubscript{11}\textbar{} and reduced RF
power feeding observed in the EB antenna.

To quantitatively analyze the electromechanical resonance
characteristics, modified Butterworth--Van Dyke (MBVD) circuit modeling
was performed for both stacks. The MBVD parameters, including motional
resistance \emph{R}\textsubscript{m}, motional inductance
\emph{L}\textsubscript{m}, motional capacitance
\emph{C}\textsubscript{m}, static capacitance \emph{C}\textsubscript{0},
and series resistance \emph{R}\textsubscript{s} provide insight into the
resonance quality factor and electromechanical coupling efficiency of ME
antennas (\textbf{Supporting Information S3}). As shown in
\textbf{Figures 5c \& 5d}, the MBVD fitting exhibits excellent agreement
with the measured impedance spectra, confirming the reliability of the
fitted MBVD parameters and enabling a quantitative assessment of how
exchange bias influences the antenna impedance and resonance
characteristics. The detailed fitting parameters can be found in
\textbf{Section 2.6} and \textbf{Supporting Information S3}.

\par\noindent\begin{minipage}{\linewidth}
\setlength{\parskip}{0.35em}\setlength{\parindent}{1.4em}
\subsection{Antenna gain of NEB and EB antennas versus anchor width}\label{antenna-gain-of-neb-and-eb-antennas-versus-anchor-width}

To compare the two stacks statistically, the minimum
\textbar{}\emph{S}\textsubscript{11}\textbar, the peak transmission
\textbar{}\emph{S}\textsubscript{21}\textbar, the resonance and maximum
radiation frequencies and the antenna gain were extracted for every
antenna with a resolved electromechanical resonance, 26 EB and 26 NEB
devices across five anchor widths, with the number of devices at each
width listed in \textbf{Supporting Information Tables S1} and
\textbf{S2}. \textbf{Figure 6} summarizes these ensemble trends. The
central result is that the EB antennas radiate more at every anchor
width, even though they are matched less well to the 50 \ensuremath{\Omega} feed.

\begin{figure}[H]
\centering
\includegraphics[width=0.90\linewidth,height=0.60\textheight,keepaspectratio]{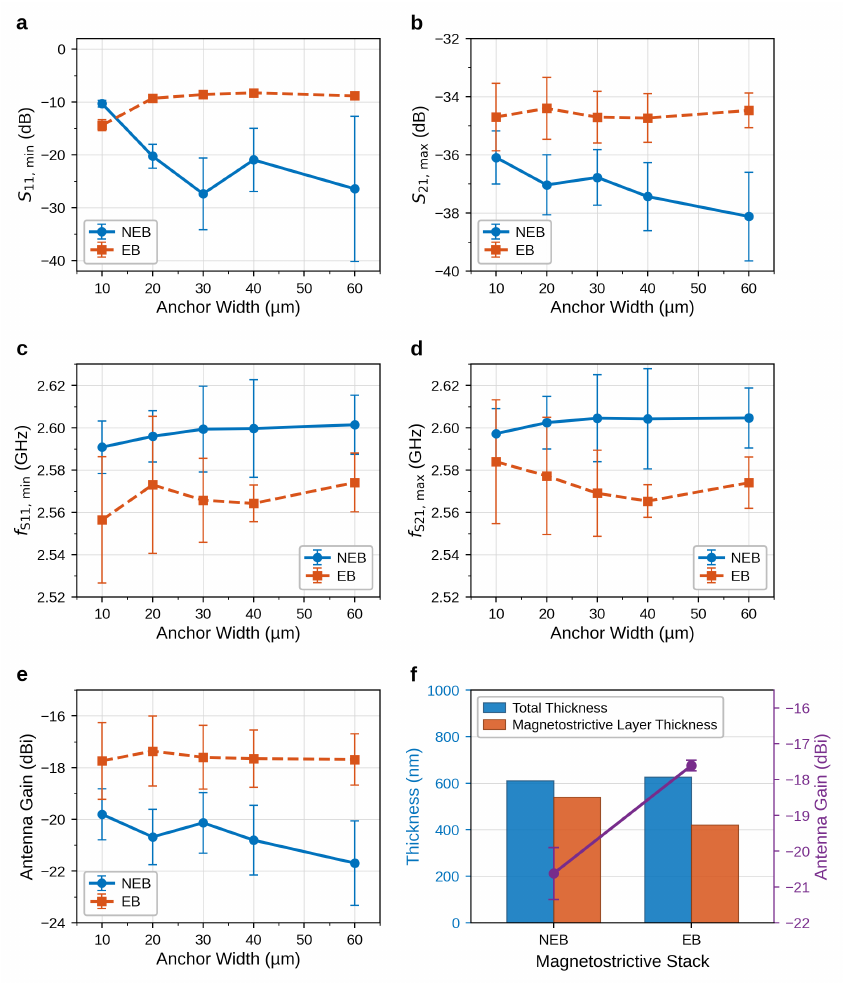}
\caption*{\textbf{Figure 6. Input reflection, resonance frequency, and radiation gain analysis versus anchor width for NEB and EB antennas.} (a) \emph{S}\textsubscript{11} dip magnitude vs anchor width. (b) \emph{S}\textsubscript{21} peak magnitude vs anchor width. (c) Electromechanical resonance frequency at minimum S\textsubscript{11} magnitude vs anchor width. (d) Maximum radiation frequency at maximum S\textsubscript{21} magnitude vs anchor width. (e) ME antenna gain vs anchor width. (f) Comparison of total magnetic stack thickness, total magnetostrictive layer (FeGaB) thickness, and ME antenna gain for NEB and EB antennas.}
\end{figure}
\end{minipage}\par\medskip

The minimum \textbar{}\emph{S}\textsubscript{11}\textbar{} of NEB
antennas deepens from \ensuremath{-}10 dB at 10 \emph{\ensuremath{\mu}}m to \ensuremath{-}30 dB at 60 \emph{\ensuremath{\mu}}m,
so wider NEB anchors deliver more of the incident power into the
resonator, whereas the EB minimum stays between \ensuremath{-}15 and \ensuremath{-}9 dB, more than
10 dB above the NEB value at wide anchors (\textbf{Figure 6a}). Despite
accepting less power, the EB antennas transmit more strongly
(\textbf{Figure 6b}). Their peak
\textbar{}\emph{S}\textsubscript{21}\textbar{} stays near \ensuremath{-}34.5 dB at
all widths, whereas the NEB transmission falls from \ensuremath{-}36 to \ensuremath{-}38 dB, an EB
advantage of up to \ensuremath{\sim}4 dB. More radiated signal from less accepted power
reflects a higher radiation efficiency of the EB resonator. Its
insensitivity to anchor width follows from the exchange-bias anisotropy,
which holds the magnetization in the single-domain state regardless of
the anchor-dependent stress, whereas in the NEB film the stress-induced
anisotropy dominates and changes with anchor width (\textbf{Section
2.3}). In both stacks the transmission peak lies slightly above the
\textbar{}\emph{S}\textsubscript{11}\textbar{} minimum, close to the
antiresonance at which radiation is strongest (\textbf{Figures 6c \&}
\textbf{6d}, \textbf{Section 2.6}), and the EB resonance lies slightly
lower, consistent with the thicker EB stack.

The transmission-based gain (\textbf{Section 4.5}) follows the same
trend (\textbf{Figure 6e}). EB antennas show a consistent 2--4 dB gain
enhancement over NEB antennas at every anchor width, corresponding to
1.6 to 2.5 times more radiated power, and raise the mean gain from \ensuremath{-}20.6
dBi for NEB to \ensuremath{-}17.6 dBi for EB antennas (\textbf{Figure 6f}).
Remarkably, this gain is obtained with only 420 nm of FeGaB, 22\% less
than the 540 nm in the NEB stack (\textbf{Figure 6f}), and under a 20\%
higher average tensile stress (279 versus 232 MPa), both of which would
by themselves reduce magnetoelectric radiation. The enhancement
originates from the canted single-domain state. In the NEB antennas, the
alternating magnetization of adjacent layers produces magnetic dipole
radiation with opposite phases, which partially cancels, whereas in the
EB antennas all layers are canted in the same direction, so the dipole
radiation driven by the acoustic wave adds constructively. These results
highlight the crucial role of magnetic domain alignment in ME antenna
performance. Additional exchange-bias units, an optimized FeGaB
thickness and array topologies\textsuperscript{8} offer routes to
further gain.

\par\noindent\begin{minipage}{\linewidth}
\setlength{\parskip}{0.35em}\setlength{\parindent}{1.4em}
\subsection{Electromechanical coupling and quality factor of NEB and EB antennas}\label{electromechanical-coupling-and-quality-factor-of-neb-and-eb-antennas}

The higher gain originates in the resonator itself. MBVD analysis of the
measured impedance (\textbf{Section 4.6}, \textbf{Figure 7}) shows that exchange bias raises the effective
electromechanical coupling by more than an order of magnitude and makes
the quality factor rise with anchor width.

\begin{figure}[H]
\centering
\includegraphics[width=0.94\linewidth,height=0.49\textheight,keepaspectratio]{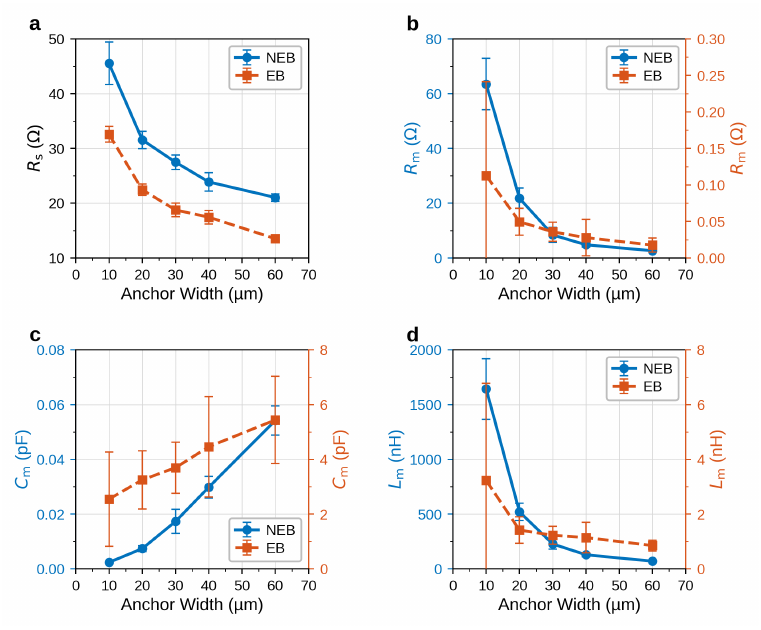}
\caption*{\textbf{Figure 7. MBVD circuit parameters versus anchor width for NEB and EB antennas}. (a) Series resistance \emph{R}\textsubscript{s} vs anchor width. (b) Motional resistance \emph{R}\textsubscript{m} vs anchor width. (c) Motional capacitance \emph{C}\textsubscript{m} vs anchor width. (d) Motional inductance \emph{L}\textsubscript{m} vs anchor width. Median static capacitances \emph{C}\textsubscript{0} are listed by anchor width in Supporting Information Tables S1 and S2.}
\end{figure}
\end{minipage}\par\medskip

The circuit elements already point to stronger transduction. In both
stacks the series resistance \emph{R}\textsubscript{s} (\textbf{Figure
7a}) and the motional resistance \emph{R}\textsubscript{m}
(\textbf{Figure 7b}) fall with anchor width, indicating lower parasitic
resistance and reduced acoustic leakage through wider anchors. EB
devices show a lower \emph{R}\textsubscript{s} (33 to 14 \ensuremath{\Omega} between 10
and 60 \emph{\ensuremath{\mu}}m, versus 46 to 21 \ensuremath{\Omega} for NEB) and an
\emph{R}\textsubscript{m} two to three orders of magnitude lower. The
lower \emph{R}\textsubscript{m} reflects a lower motional loss. In the
canted single-domain EB film the magnetostriction oscillates coherently
under the acoustic wave, whereas the multidomain NEB film responds
non-uniformly to the piezoelectric strain and dissipates mechanical
energy. EB devices also show a much larger motional capacitance
\emph{C}\textsubscript{m} and a lower motional inductance
\emph{L}\textsubscript{m} (\textbf{Figure 7c \&} \textbf{d}), so the
motional branch, which represents the mechanical resonance, dominates
their impedance.

\par\noindent\begin{minipage}{\linewidth}
\setlength{\parskip}{0.35em}\setlength{\parindent}{1.4em}
This stronger motional branch widens the separation
between the series and parallel resonances \emph{f}\textsubscript{s} and
\emph{f}\textsubscript{p}. The NEB \emph{f}\textsubscript{s} stays near
2.6 GHz at all widths, whereas the EB \emph{f}\textsubscript{s}
decreases slightly with width, indicating that the exchange-bias layers
make the acoustic mode more sensitive to boundary loading
(\textbf{Figure 8a}). The EB \emph{f}\textsubscript{p} is slightly lower
than the NEB value because of its lower \emph{f}\textsubscript{s} (mean
2.573 versus 2.601 GHz, \textbf{Figure 8b}), but lies further above
\emph{f}\textsubscript{s}.

\begin{figure}[H]
\centering
\includegraphics[width=0.96\linewidth,height=0.56\textheight,keepaspectratio]{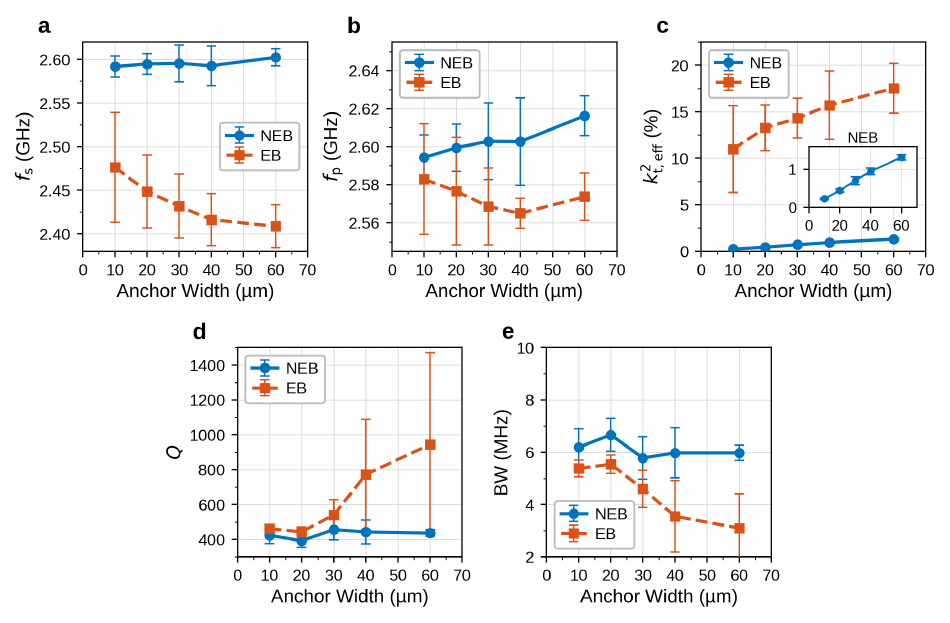}
\caption*{\textbf{Figure 8. Electromechanical resonance characteristics versus anchor width for NEB and EB antennas.} (a) Series resonance frequency \emph{f}\textsubscript{s} vs anchor width. (b) Parallel resonance frequency \emph{f}\textsubscript{p} vs anchor width. (c) Effective electromechanical coupling coefficient \emph{k}\textsubscript{t}\textsuperscript{2}\textsubscript{\emph{,}eff} vs anchor width. (d) Quality factor \emph{Q} vs anchor width. (e) Bandwidth vs anchor width.}
\end{figure}
\end{minipage}\par\medskip

Because \emph{f}\textsubscript{p} =
\emph{f}\textsubscript{s}(1 +
\emph{C}\textsubscript{m}/\emph{C}\textsubscript{0})\textsuperscript{1/2},
the coupling is set by the ratio of \emph{C}\textsubscript{m} to the
static capacitance \emph{C}\textsubscript{0} (\textbf{Supporting}
\textbf{Information Tables S1} and \textbf{S2}), which is 0.12 for EB
and 0.005 for NEB devices (medians). With
\emph{k}\textsubscript{t,eff}\textsuperscript{2} =
(\emph{\ensuremath{\pi}}\textsuperscript{2}/8)(\emph{f}\textsubscript{p}\textsuperscript{2}
\ensuremath{-}
\emph{f}\textsubscript{s}\textsuperscript{2})/\emph{f}\textsubscript{s}\textsuperscript{2}
=
(\emph{\ensuremath{\pi}}\textsuperscript{2}/8)\emph{C}\textsubscript{m}/\emph{C}\textsubscript{0}
(\textbf{Section 4.6}), the EB antennas therefore reach an effective
electromechanical coupling of 11--18\% (up to 21.6\% in the best
device), rising with anchor width, compared with below 1.5\% for NEB
antennas, 13 to 49 times lower depending on anchor width (\textbf{Figure
8c}). These values are two to three times the 6\% to 7\% coupling of AlN
resonators. Acoustic stack design alone raises the effective coupling of
AlN resonators by only about 14\%, at the optimal electrode
thickness,\textsuperscript{44} so the excess indicates a
magnetoelastically enhanced effective coupling that includes a
\ensuremath{\Delta}\emph{E}-effect contribution of the exchange-biased layers, together
with lower mechanical damping and stronger strain transfer through the
pinned magnetostrictive layers. A larger
\emph{k}\textsubscript{t,eff}\textsuperscript{2} makes more mechanical
energy available to couple into the magnetostrictive layer and then into
radiation. The radiation peak (\textbf{Figure 6d}) coincides with
\emph{f}\textsubscript{p} (\textbf{Figure 8b}), where the input
impedance, and therefore the voltage across the AlN layer, is highest,
so the larger piezoelectric field drives larger strain and
magnetostrictive oscillation.

The quality factor reveals the second effect of exchange bias, the
removal of a loss channel (\textbf{Figure 8d \& e}). \emph{Q} is set by
anchor loss, intrinsic material loss and additional channels such as
magnetic damping, eddy currents and domain-wall motion. NEB antennas
keep \emph{Q} near 430 and a bandwidth near 6 MHz at every width
(Spearman \emph{\ensuremath{\rho}} = 0.24, \emph{p} = 0.24), so their \emph{Q} is
limited by a loss that does not depend on the anchor. EB antennas show
\emph{Q} rising from a mean of 461 at 10 \emph{\ensuremath{\mu}}m to 944 at 60
\emph{\ensuremath{\mu}}m, exceeding 1000 in the best devices (up to 1958), while the
bandwidth falls from 5.4 to 3.1 MHz (\emph{\ensuremath{\rho}} = 0.73, \emph{p} = 2 \ensuremath{\times}
10\textsuperscript{\ensuremath{-}5}). At 40 and 60 \emph{\ensuremath{\mu}}m, the EB \emph{Q} is
twice the NEB \emph{Q} (mean 866, \emph{n} = 11, versus 441, \emph{n} =
7, Mann--Whitney \emph{U} test \emph{p} = 8 \ensuremath{\times} 10\textsuperscript{\ensuremath{-}4}).
Magnetoelastic loss from domain-wall motion in the multidomain NEB film
is a width-independent channel, and its suppression in the single-domain
EB film leaves the anchor as the dominant loss. The 7\% higher Gilbert
damping of the EB stack along its operating direction is far smaller
than the loss it removes, and the higher damping of the antiparallel
branch (\textbf{Section 2.1}) does not enter, because the devices
operate with the magnetization along the pinning direction.

Together, the more than tenfold higher coupling and the anchorlimited
\emph{Q} of the EB antennas convert more of the electrical input into
mechanical motion and then into magnetoelectric radiation, which yields
the 2--4 dB higher gain of \textbf{Figure 6e}. Anchor width sets the
mechanical boundary conditions in both stacks, and exchange bias
amplifies the benefit of wider anchors, so EB devices with wide anchors
achieve the best balance between impedance, quality factor and ME
transduction. These results link the MBVD-derived parameters to the RF
performance of FBAR ME antennas and give a design pathway that combines
magnetic stack engineering with mechanical geometry control.

\par\noindent\begin{minipage}{\linewidth}
\setlength{\parskip}{0.35em}\setlength{\parindent}{1.4em}
\subsection{Comparison with reported ME antennas}\label{comparison-with-reported-me-antennas}

\textbf{Figure 9} places these results among reported thin-film ME
antennas. The coupling and quality-factor product
\emph{k}\textsubscript{t}\textsuperscript{2}\textsubscript{\emph{,}eff}\emph{Q},
a common figure of merit for acoustic resonators, reaches a median of 75
(19.7 to 395) across the EB devices, compared with 2.5 for the NEB
devices of this work, 0.95 for the SMR ME antenna
(\emph{k}\textsubscript{t}\textsuperscript{2}\textsubscript{\emph{,}eff}
= 1.0\%, \emph{Q} = 95, with the same definition of
\emph{k}\textsubscript{t}\textsuperscript{2}\textsubscript{\emph{,}eff})\textsuperscript{9}
and 12.6 for the 61 MHz nanoplate ME resonator
(\emph{k}\textsubscript{t}\textsuperscript{2}\textsubscript{\emph{,}eff}
= 1.35\%, \emph{Q} = 930)\textsuperscript{11} (\textbf{Figure 9a}). In
gain, a single EB antenna (\ensuremath{-}17.6 dBi) reaches the level of the 3 \ensuremath{\times} 3
FBAR ME antenna array reported previously (\ensuremath{-}17.3 dBi)\textsuperscript{8}
and is comparable to or above single FBAR (\ensuremath{-}18 dBi),\textsuperscript{11}
SMR (\ensuremath{-}18.8 dBi)\textsuperscript{9} and 4.97 GHz SMR (\ensuremath{-}25.1
dBi)\textsuperscript{45} ME antennas (\textbf{Figure 9b}).

\begin{figure}[H]
\centering
\includegraphics[width=1\linewidth,height=0.47\textheight,keepaspectratio]{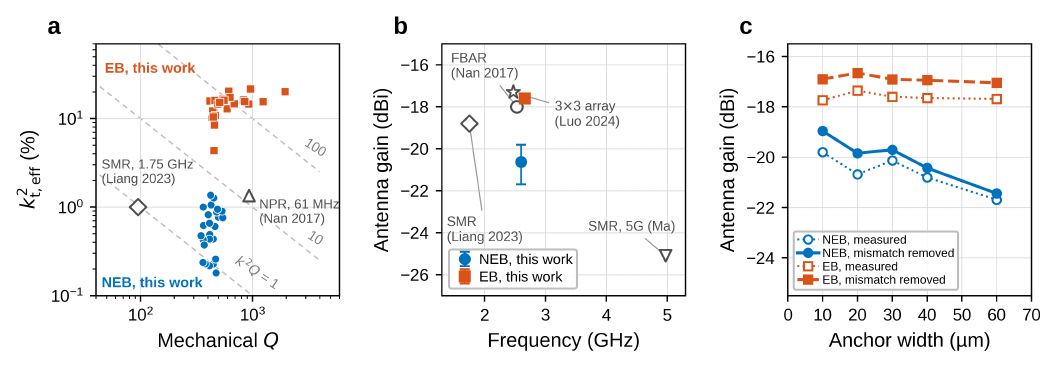}
\caption*{\textbf{Figure 9. Comparison with reported ME antennas.} (a) Effective coupling \emph{k}\textsubscript{t}\textsuperscript{2}\textsubscript{\emph{,}eff} versus mechanical \emph{Q} for every NEB and EB device of this work and for the ME resonators that report both quantities.\textsuperscript{9,11} Dashed lines mark constant \emph{k}\textsubscript{t}\textsuperscript{2}\textsubscript{\emph{,}eff}\emph{Q}. (b) Antenna gain versus frequency for thin-film ME antennas,\textsuperscript{8,9,11,45} with the range of the five anchor-width means for this work. (c) Transmission-based gain of NEB and EB antennas before (open symbols) and after (filled symbols) removing the impedance-mismatch loss at \emph{f}\textsubscript{p}, rebuilt from the fitted MBVD elements of each device.}
\end{figure}
\end{minipage}\par\medskip

Because the EB antennas are matched less well to the 50 \ensuremath{\Omega} feed
(\textbf{Section 2.5}), the mismatch loss at \emph{f}\textsubscript{p}
was rebuilt for every device from its complex input impedance,
calculated with the fitted MBVD elements and \emph{R}\textsubscript{0}
in series with \emph{C}\textsubscript{0} (\textbf{Section 4.6}). The
rebuilt impedances reproduce the measured minimum
\textbar{}\emph{S}\textsubscript{11}\textbar{} within about 1 dB. The
mismatch loss stays below 1 dB in both stacks, 0.25 to 0.84 dB for NEB
and 0.64 to 0.84 dB for EB antennas, and removing it increases the EB
gain advantage from 3.0 to 3.2 dB on average (\textbf{Figure 9c}). The
larger difference in minimum
\textbar{}\emph{S}\textsubscript{11}\textbar{} reported in
\textbf{Section 2.5} arises near \emph{f}\textsubscript{s}, whereas
radiation peaks near \emph{f}\textsubscript{p}, where both stacks are
matched to the feed within 1 dB. The higher gain of the EB antennas
therefore originates in the radiating magnetic stack rather than in
impedance matching.

\section{Conclusion}\label{conclusion}

Exchange bias has been introduced into GHz FBAR ME antennas through
FeGaB/MnIr magnetostrictive stacks. It adds a 29 Oe unidirectional
anisotropy that raises the self-biased FMR frequency from 1.85 to 2.70
GHz, next to the 2.57 GHz acoustic resonance, at a 7\% increase in
Gilbert damping, and it holds the released magnetostrictive film in a
layer-wise canted single-domain state instead of the stress-driven
multidomain state of FeGaB/SiO\textsubscript{2} stacks. Across 52
antennas and five anchor widths, this magnetic state strengthens the
electromechanical transduction of the resonator. The effective
electromechanical coupling rises more than tenfold (11--18\% versus
below 1.5\%), the quality factor becomes anchor-limited and doubles at
wide anchors, and the radiation gain increases by 2--4 dB at every
anchor width with 22\% less magnetostrictive material. Anchor geometry
defines the mechanical boundary conditions, whereas the exchange-biased
magnetic state governs how efficiently mechanical energy is converted
into magnetic radiation, so the two act as complementary design
parameters. The resulting coupling and quality-factor product exceeds
that of reported ME resonators sixfold.

Exchange bias thus becomes a materials design parameter for bias-free,
miniaturized GHz ME antennas, and the same engineering of the magnetic
domain state can be applied to other magnetoelectric and magnetoacoustic
devices. Device-level FMR on released resonators and thickness-matched
control stacks offer the next steps toward exchange-biased ME antennas
optimized for wireless, biomedical and embedded systems.

\section{Experimental Section}\label{experimental-section}

\subsection{Fabrication Process Flow}\label{fabrication-process-flow}

The ME antennas were fabricated on 4-inch high-resistivity Si wafers using microsystem technology (\textbf{Figure 2a}). The Ta (10 nm)/Pt (100 nm) bottom electrode was patterned by lift-off after magnetron sputtering. A 500 nm AlN piezoelectric film was deposited by pulsed reactive DC magnetron sputtering. The bottom-electrode via was opened by phosphoric-acid wet etching and the resonator disc was patterned by reactive ion etching. The Cr (10 nm)/Au (100 nm) top electrode was deposited and patterned by lift-off before dicing.

The magnetic multilayers were deposited by multi-source magnetron sputtering under a 300 Oe in-situ magnetic field and patterned by lift-off. The magnetostrictive alloy was (Fe\textsubscript{80}Ga\textsubscript{20})\textsubscript{88}B\textsubscript{12}; exchange bias was introduced by adjacent Mn\textsubscript{80}Ir\textsubscript{20}. Ta (5 nm)/Cu (6 nm) seed layers establish the MnIr texture, SiO\textsubscript{2} (5 nm) spacers decouple the magnetic layers and suppress eddy currents, and an Al (10 nm) cap passivates the stack.

\textbf{NEB stack}: Ta (5 nm)/{[}FeGaB (45 nm)/SiO\textsubscript{2} (5
nm){]}\textsubscript{11} /FeGaB (45 nm)/Al (10 nm)

\textbf{EB stack}: {[}Ta (5 nm)/Cu (6 nm)/MnIr (12 nm)/FeGaB (60
nm)/SiO\textsubscript{2}(5 nm){]}\textsubscript{7}/Al (10 nm)

After deposition, the samples were annealed in a DC magnetic field (1100
Oe at 270\textsuperscript{\ensuremath{^{\circ}}}C for 30 min) under an inert Ar atmosphere
(\textbf{Figure 2b}), after which the samples were air-cooled. Annealing
was done to set the exchange bias direction on heating above the
blocking temperature of the antiferromagnetic layer (MnIr). The magnetic
field during the annealing was perpendicular to the anchor direction.
The annealed substrates were cleaned and the resonators released by XeF\textsubscript{2} etching of the underlying Si.

\subsection{Broadband FMR measurement}\label{broadband-fmr-measurement}

The dynamic magnetic properties of EB and NEB stacks were characterized
using a broadband ferromagnetic resonance (FMR) setup. Samples were
positioned face-down on a short-terminated CPW with a signal-line width
of 200 \emph{\ensuremath{\mu}}m to ensure inductive coupling with the microwave
excitation field. During measurements, a continuous-wave microwave
signal at a given RF frequency was input to the CPW, while the DC
magnetic field was swept. A small AC field modulation, generated by
Helmholtz coils, was superimposed on this DC sweep. The modulated
transmitted signal was then detected using a lock-in amplifier, yielding
the first derivative of the absorbed power with respect to the applied
field, dP/dH, as a function of H at each RF frequency.

Measurements were performed at discrete frequencies from 4 to 17 GHz in
100 or 200 MHz steps. Each d\emph{P}/d\emph{H} spectrum was fitted with
a derivative Dysonian lineshape to extract the resonance field
\emph{H}\textsubscript{res} and the peak-to-peak linewidth \ensuremath{\Delta}\emph{H}.
The frequency dependence of \emph{H}\textsubscript{res} was fitted with
the Kittel equation, using uniaxial anisotropy
\emph{H}\textsubscript{k,u} for the NEB stack and, for the bidirectional
EB sweeps, a joint two-branch model with shared \emph{\ensuremath{\gamma}},
\emph{H}\textsubscript{k,u} and 4\emph{\ensuremath{\pi}M}\textsubscript{s} and a single
exchange-bias field \ensuremath{\pm}\emph{H}\textsubscript{EB}. The Gilbert damping
\emph{\ensuremath{\alpha}} and inhomogeneous broadening \ensuremath{\Delta}\emph{H}\textsubscript{0} were
extracted from the linear dependence of \ensuremath{\Delta}\emph{H} on frequency, using
the \emph{\ensuremath{\gamma}} of the corresponding Kittel fit. The fitting functions are
given in \textbf{Supporting Information S5}.

\subsection{MOKE imaging and topography measurements}\label{moke-imaging-and-topography-measurements}

Magnetization loops and quasi-static magnetic domain patterns during
magnetic sweeping were imaged using a custom-built magneto-optical Kerr
effect (MOKE) imaging setup\textsuperscript{37,38} with an oblique plane
of incidence illumination. The MOKE probes the top magnetic layer of the
multilayer. The system is equipped with a rotatable electromagnet for
in-plane magnetic field reversal. Magnetic hysteresis loops along and
perpendicular to the antenna axis were measured using the same MOKE
microscope. The illumination path was adjusted to compensate for the
bending of the antenna surfaces, enabling in-plane magnetization
sensitivity across most of the bent antenna surface

A calibrated focus-variation method\textsuperscript{39,40} reconstructed the surface topography from axial image stacks acquired with a piezoelectric stage, a polarized microscope with green illumination, a 0.9 numerical-aperture objective, and a 100 nm axial step. Images were Gaussian-filtered and the height of each pixel was inferred from its maximum Tenengrad sharpness measure, calculated using Sobel gradients.\textsuperscript{41} Reconstructed height maps and line profiles were used to quantify antenna bending.

\subsection{Stress and anisotropy calculations for NEB and EB antennas}\label{stress-and-anisotropy-calculations-for-neb-and-eb-antennas}

The residual stress in the released resonators was estimated from the
measured curvature (\emph{\ensuremath{\kappa}} = \ensuremath{-}4.4 mm\textsuperscript{\ensuremath{-}1} for NEB and
\ensuremath{-}5.1 mm\textsuperscript{\ensuremath{-}1} for EB, negative for upward bending in the
sign convention of the strain given below) with a bilayer model. The
magnetic stack forms the top layer with a thickness-weighted effective
Young's modulus (124 GPa for NEB and 136 GPa for EB) and the 500 nm AlN
layer (330 GPa) forms the bottom layer. The bending strain
\emph{\ensuremath{\varepsilon}}(\emph{z}) = \ensuremath{-}\emph{\ensuremath{\kappa}}(\emph{z} \ensuremath{-} \emph{\ensuremath{\delta}}) about the neutral
axis \emph{\ensuremath{\delta}} gives the stress profile \emph{\ensuremath{\sigma}}(\emph{z}) =
\emph{E\ensuremath{\varepsilon}}(\emph{z}), which was averaged over the magnetic stack
thickness. The magnetoelastic anisotropy \emph{K}\textsubscript{me} =
(3/2)\emph{\ensuremath{\lambda}}\textsubscript{s}\emph{\ensuremath{\sigma}}, with \emph{\ensuremath{\lambda}}\textsubscript{s} =
70 ppm, was compared with the magnetic anisotropy
\emph{K}\textsubscript{u} =
(1/2)\emph{\ensuremath{\mu}}\textsubscript{0}\emph{M}\textsubscript{s}\emph{H}\textsubscript{k}
obtained from VSM. The calculation equations and numerical results are given in \textbf{Supporting Information S4}.

\subsection{RF measurements}\label{rf-measurements}

The ME antenna S-parameters were measured with a two-port vector network analyzer (VNA) using a nonmagnetic ground-signal probe at port 1 and a broadband receiving horn (1--12 GHz) at port 2, with a 24.1 cm separation and $-10$ dBm input power (\textbf{Supporting Information, Figure S2}). The two probe ports were calibrated using an RF calibration substrate before replacing the port-2 probe with the horn. The ME-to-horn transmission $S_{21,\mathrm{ME-horn}}$ and a horn-to-horn reference $S_{21,\mathrm{ref}}$ were measured at the same separation. The ME antenna gain is calculated by:

\begin{equation*}
G_{\mathrm{ME}}=G_{\mathrm{R}}+20\log_{10}\frac{|S_{21,\mathrm{ME-horn}}|}{|S_{21,\mathrm{ref}}|}
\end{equation*}

where \emph{G}\textsubscript{R} is the gain of the reference horn
antenna in the unit of dBi.\textsuperscript{8} This two-horn
substitution gives a transmission-based gain that compares the two
device sets under identical conditions.

\subsection{MBVD model fitting and parameter calculation}\label{mbvd-model-fitting-and-parameter-calculation}

The input impedance of each antenna was calculated from the measured
reflection as \emph{Z}\textsubscript{11} = \emph{Z}\textsubscript{0}(1 +
\emph{S}\textsubscript{11})/(1 \ensuremath{-}\emph{S}\textsubscript{11}) and its
magnitude was fitted by non-linear least squares with the MBVD model, in
which a series resistance \emph{R}\textsubscript{s} precedes a static
capacitance \emph{C}\textsubscript{0} in parallel with a motional
\emph{R}\textsubscript{m}--\emph{L}\textsubscript{m}--\emph{C}\textsubscript{m}
branch. The fitted impedance was then compared with the measured
magnitude and phase. A series resistance \emph{R}\textsubscript{0} in
the static-capacitance branch was included and found negligible for all
52 devices (median below 0.001 \ensuremath{\Omega}, maximum 0.026 \ensuremath{\Omega}). The series and
parallel resonance frequencies \emph{f}\textsubscript{s} and
\emph{f}\textsubscript{p}, the effective coupling
\emph{k}\textsubscript{t,eff}\textsuperscript{2} =
(\emph{\ensuremath{\pi}}\textsuperscript{2}/8)(\emph{f}\textsubscript{p}\textsuperscript{2}
\ensuremath{-}\emph{f}\textsubscript{s}\textsuperscript{2})/\emph{f}\textsubscript{s}\textsuperscript{2},
the definition commonly used for MBVD-extracted acoustic resonators and
in our earlier ME antenna work,\textsuperscript{9,42,43} the mechanical
quality factor \emph{Q} and the bandwidth were calculated from the
fitted elements with the expressions in \textbf{Supporting Information
S5}. Trends with anchor width were tested with the Spearman rank
correlation, and EB and NEB devices were compared with the two-sided
Mann--Whitney \emph{U} test, which compares two groups by the ranks of
their values without assuming a normal distribution.

\section*{Declaration of generative artificial intelligence in the writing and revision process}\label{declaration-of-generative-artificial-intelligence-in-the-writing-and-revision-process}

During the preparation and revision of this work, the authors used
Claude (Anthropic) for language editing, for checking and revising
analysis and plotting code, and for consistency checks of the reported
values. The authors performed and verified all analyses and take full
responsibility for the content of this publication.

\section*{Acknowledgements}\label{acknowledgements}

This work is funded in part by the U.S. National Science Foundation
(NSF) Future of Semiconductors (FuSe) program under Award No. 2329062
and by Winchester Technologies, LLC through subcontracts from U.S. Army
STTR/SBIR awards, including SBIR Phase II awards W31P4Q-23-C-0049 and
W31P4Q-22-C-0031. The authors PV and NS acknowledge the funding from the
Alexander von Humboldt foundation via Feodor-Lynen-fellowship. P. V.
acknowledges funding by Deutsche Forschungsgemeinschaft (DFG, German
Research Foundation) through ``Eigene Stelle'' via project number
VE1513/2-1. JM and FG acknowledge funding by the DFG -- MC9/22-1. J. M.
and D. M. acknowledge funding by the DFG -- SFB 1261 ``From Composite
Materials to Biomagnetic Diagnostics''. This work was performed in part
at the Center for Nanoscale Systems (CNS), a member of the National
Nanotechnology Coordinated Infrastructure (NNCI), which is supported by
the National Science Foundation under award no. ECCS-2025158.

We acknowledge support from Dr. Vijaysankar Kalappattil and Professor
Mingzhong Wu for support in magnetic hysteresis measurements. The
authors acknowledge the technical work and cleanroom staff members of
the George J. Kostas Nanoscale Technology and Manufacturing Research
Center at Northeastern University for their support and assistance with
device fabrication.

\section*{Author contributions}\label{author-contributions}

P.V. and B.L. contributed equally to this work. P.V., B.L., J.M. and
N.-X.S. conceived the study. P.V., B.L., E.M. and D.M. fabricated the
devices, including photolithography, deposition of Pt, AlN, Au and
magnetic stacks. F.G. and J.M. performed the MOKE magnetometry and
domain imaging. P.V. and B.L. carried out the broadband FMR measurement
and ME antenna S parameter measurements. B.L. performed the MBVD
extraction and the statistical analysis, and P.V. performed the stress
and anisotropy calculations. I.M.-R. and S.M.S.A. designed the mask.
P.V. and B.L. wrote the manuscript with input from all authors. D.M.,
J.M. and N.-X.S. supervised the work, and M.S., D.M., J.M. and N.-X.S.
acquired funding and provided resources. All authors discussed the
results and approved the submitted manuscript.

\section*{Data availability}\label{data-availability}

The data that support the presented study are available from the
corresponding author upon reasonable request.

\section*{Conflicts of Interest}\label{conflicts-of-interest}

The authors declare no conflict of interest.

\FloatBarrier
\clearpage\section*{Graphical abstract}\label{table-of-contents}

Exchange bias from antiferromagnetic MnIr provides a magnetic domain
engineering strategy for GHz magnetoelectric antennas. Driving the
magnetostrictive layer from a multidomain to a canted single-domain
state suppresses magnetic losses and shifts the self-biased
ferromagnetic resonance toward the acoustic resonance, raising radiation
gain by 2 to 4 dB, mechanical quality factors above 1000, and effective
electromechanical coupling more than tenfold.

\textbf{From Multi-Domain to Canted Single-Domain States for Efficient
GHz Operation: Exchange Bias in Magnetoelectric Antennas}

\begin{center}\includegraphics[width=0.76\linewidth,height=0.68\textheight,keepaspectratio]{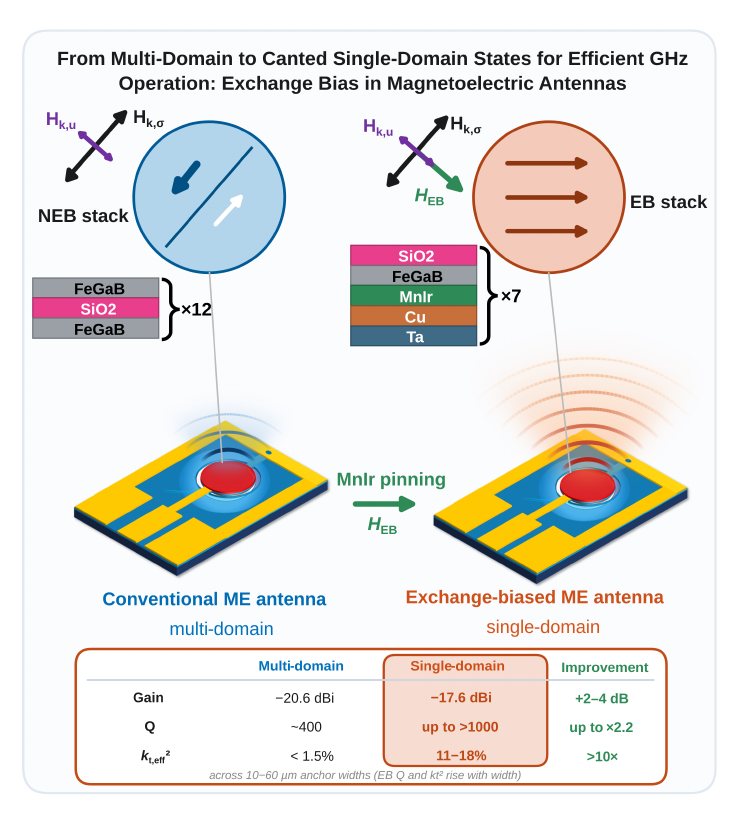}\end{center}

\clearpage
\section*{Supporting Information}\label{supporting-information}
\begin{center}
\textbf{From Multi-Domain to Canted Single-Domain States for Efficient GHz Operation: Exchange Bias in Magnetoelectric Antennas}\\[4pt]
Prasanth Velvaluri and Bin Luo (co-first authors); Florian Gossing; Erik Mackensen; Isabel Martos-Repath; Seyed Mahdi Seyed Abrishami; Mohan Sanghadasa; Dirk Meyners; Jeffrey McCord; Nian-Xiang Sun.
\end{center}

\par\noindent\begin{minipage}{\linewidth}
\setlength{\parskip}{0.35em}\setlength{\parindent}{1.4em}
\subsection*{S1. Exchange Bias In FeGaB/MnIr System}\label{supporting-information-s1.-exchange-bias-in-fegabmnir-system}

Vibrating sample magnetometry (VSM) measurements of the easy- and
hard-axis hysteresis loops for FeGaB layers with varying thicknesses,
combined with a constant MnIr layer thickness, are shown in
\textbf{Figure S1a}. The exchange bias field
(\emph{H}\textsubscript{EB}) decreases with increasing FeGaB thickness
from 40 to 60 nm, as summarized in \textbf{Figure S1b}. The objective of
this study was to achieve a shifted hysteresis loop that defines a
well-controlled magnetic state at zero bias field, while retaining
sufficient magnetic responsiveness for antenna operation. As evident
from \textbf{Figure S1a}, thinner exchange-biased FeGaB layers in this
range exhibit larger \emph{H}\textsubscript{EB} values, which strongly
pin the magnetization and render such layers less suitable for antenna
applications. The 40 and 50 nm layers follow the inverse
proportionality, with \emph{H}\textsubscript{EB} \ensuremath{\cdot}
\emph{t}\textsubscript{FM} \ensuremath{\approx}1.6 Oe \emph{\ensuremath{\mu}}m, whereas the 30 and 60 nm
layers fall below it, by about 47\% and 30\%, respectively, consistent
with interfacial roughness, microstructural variation or incomplete
exchange coupling at these thicknesses.

\begin{figure}[H]
\centering
\includegraphics[width=0.97\linewidth,height=0.44\textheight,keepaspectratio]{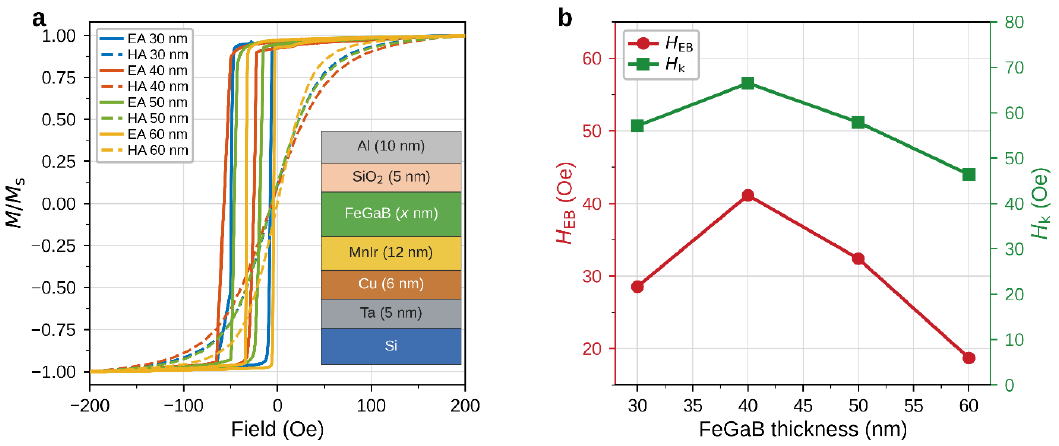}
\caption*{\textbf{Figure S1.} (a) VSM hysteresis loops along the easy and hard axes for FeGaB/MnIr bilayers, showing the effect of varying FeGaB thickness while keeping MnIr constant, used to evaluate exchange bias behavior. (b) Exchange bias field \emph{H}\textsubscript{EB} as a function of FeGaB thickness for FeGaB(\emph{t}\textsubscript{FM})/MnIr (12 nm) bilayers. The 40 and 50 nm points follow the 1/\emph{t}\textsubscript{FM} scaling of the interfacial exchange-bias model, whereas the 30 and 60 nm points fall below it, consistent with interfacial roughness, microstructural variation or incomplete exchange coupling, as discussed in the text.}
\end{figure}
\end{minipage}\par\medskip

FeGaB thickness exceeding 60 nm was not explored for two primary
reasons. First, prior studies and experimental experience indicate that
single FeGaB layers thicker than 60 nm suffer from increased
eddy-current losses when operated in the 2--3 GHz frequency range.
Second, thicker FeGaB layers exhibit unstable magnetization behavior,
characterized by hysteresis loop shifts toward both positive and
negative field directions. This results in two possible magnetization
states at zero bias field, which compromises the fundamental role of the
exchange-biased layer in establishing a unique and stable magnetic
configuration. Based on these considerations, a FeGaB thickness of 60
nm, combined with a 12 nm MnIr layer, was selected, providing an optimal
balance among exchange bias strength, magnetic stability, and
high-frequency performance.

The exchange bias was achieved in the current stack by depositing
bilayers of FeGaB and MnIr, which form the required ferromagnetic and
antiferromagnetic pair. To understand the exchange bias, the MnIr layer
thickness was kept constant at 12 nm, and the FeGaB layer thickness
varied from 30 nm to 60 nm in 10 nm increments.

\par\noindent\begin{minipage}{\linewidth}
\subsection*{S2. RF Characterization Set-Up}\label{supporting-information-s2.-rf-characterization-set-up}
\begin{figure}[H]
\centering
\includegraphics[width=0.91\linewidth,height=0.55\textheight,keepaspectratio]{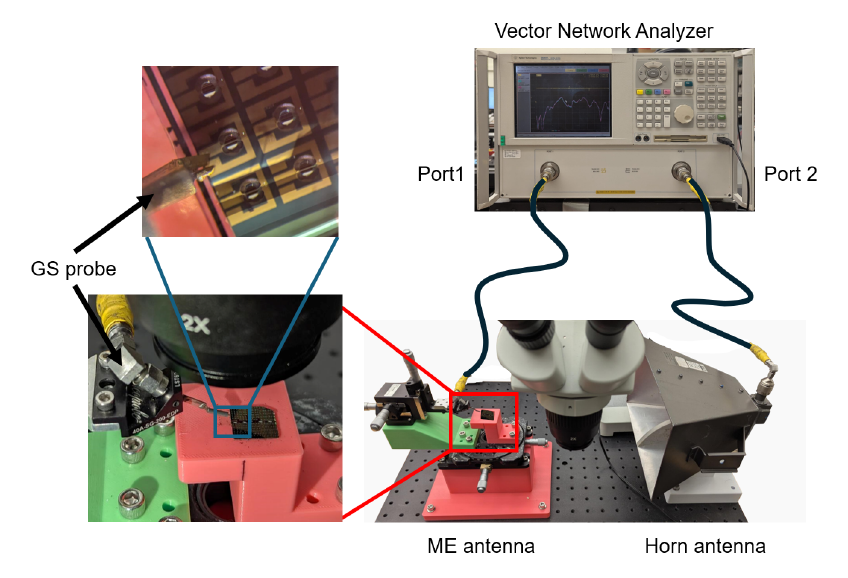}
\caption*{\textbf{Figure S2. ME antenna measurement set-up to investigate the S-parameters as a function of frequency.} The setup consists of ME antennas and a Horn antenna, which are separated by 9.5 inches and are connected to port 1 and port 2 of the VNA, respectively. The inset images show how the GS probe was landed on the top and bottom electrodes of ME antennas.}
\end{figure}
\end{minipage}\par\medskip

\subsection*{S3. MBVD Parameter Fitting Results}\label{supporting-information-s3.-mbvd-parameter-fitting-results}

\textbf{Tables S1 and S2} summarize the modified Butterworth--Van Dyke (MBVD) fitting results for the complete population of 26 exchange-biased (EB) and 26 non-exchange-biased (NEB) magnetoelectric antenna devices, grouped by anchor width. The tables report device counts, mean resonance frequencies, bandwidth, quality factor and effective coupling, and median static capacitance, capacitance ratio and goodness-of-fit metrics (RMSE, RSE and $R^2$). Motional parameter trends are shown in Figure 7; the full device-level fitting records are available upon reasonable request as described in the Data availability statement.

Across all devices, the MBVD model reproduces the measured impedance
spectra with consistently low RMSE values and small RSE, indicating
minimal deviation between the fitted and experimental data over the
frequency range of interest. In addition, the extracted
\emph{R}\textsuperscript{2} values are close to unity for both stacks,
demonstrating that the MBVD model captures the dominant
electromechanical resonance features with high fidelity. The overall
consistency of the fitted parameters and goodness-of-fit metrics across
multiple devices and two different magnetic stacks confirms the
robustness of the fitting procedure and validates the use of the MBVD
framework for quantitatively analyzing the electromechanical response of
the ME antennas.

\subsection*{S4. Stress And Anisotropy Calculations For NEB And EB Antennas}\label{supporting-information-s4.-stress-and-anisotropy-calculations-for-neb-and-eb-antennas}

A bi-layer geometry was considered for evaluating the intrinsic stress
in the released resonators. The interface between the FeGaB and the AlN
layers was set at z=0. At the top, the FeGaB layer occupies 0\ensuremath{\leq}z\ensuremath{\leq}h, while
at the bottom the AlN layer occupies \ensuremath{-}H\ensuremath{\leq}z\ensuremath{\leq}0.

Local strain due to bending is:

\begin{equation*}
\varepsilon(z)=-\kappa(z-\delta)\tag{S1}
\end{equation*}

where \emph{\ensuremath{\kappa}} is the measured curvature, \emph{\ensuremath{\delta}} represents distance
from interface (z=0) to neutral axis (\emph{\ensuremath{\sigma}} = 0), and \emph{z} is the
position coordinates through thickness.

This corresponds to stress:

\begin{equation*}
\sigma(z)=E\,\varepsilon(z)\tag{S2}
\end{equation*}

where \emph{E} is Young's modulus and \emph{\ensuremath{\sigma}} represents stress.

The position of the neutral axis can be determined by:

\begin{equation*}
\delta=\frac{h^2E_{\mathrm{top}}-H^2E_{\mathrm{bot}}}{2\left(hE_{\mathrm{top}}+HE_{\mathrm{bot}}\right)}\tag{S3}
\end{equation*}

where \emph{h} is the top layer thickness; \emph{H} is the bottom layer
thickness; \emph{E\textsubscript{top}} is Young's modulus of the top
layer; and \emph{E\textsubscript{bot}} is Young's modulus of bottom
layer.

The obtained stress from Equation (S2) is a function of the thickness.
So, one can obtain the stress at the bottom and top of the layer and
integrate with thickness to get the average value.

\begin{equation*}
\sigma_{\mathrm{avg}}=\frac{1}{t_{\mathrm{total}}}\int_0^{t_{\mathrm{total}}}\left(\sigma_{t=0}+\frac{\sigma_{t_{\mathrm{total}}}-\sigma_{t=0}}{t_{\mathrm{total}}}t\right)\mathrm{d}t\tag{S4}
\end{equation*}

Where \emph{\ensuremath{\sigma}\textsubscript{avg}} is the average stress,
\emph{t\textsubscript{total}} is the total thickness of the film,
\emph{\ensuremath{\sigma}\textsubscript{t}}\textsubscript{=0} the resulting stress at
thickness of 0 nm and \emph{\ensuremath{\sigma}\textsubscript{ttotal}} is the resulting
stress at the total thickness.

\textbf{Numerical results.} The magnetic multilayer effective modulus is the thickness-weighted value $E_{\mathrm{eff}}=\sum_i t_iE_i/\sum_i t_i$, with individual layer thicknesses given in Section 4.1. For both devices the AlN layer thickness is 500 nm and its Young's modulus is 330 GPa. The magnetic anisotropy energies were evaluated using $K_{\mathrm{me}}=(3/2)\lambda_s\sigma$, with $\lambda_s=70$ ppm, and $K_{\mathrm{u}}=(1/2)\mu_0 M_s H_k$ for NEB and $K_{\mathrm{eff}}=(1/2)\mu_0 M_s H_{\mathrm{eff}}$ for EB. The numerical results are:

\begin{center}
\small\setlength{\tabcolsep}{8pt}\renewcommand{\arraystretch}{1.10}
\begin{tabular}{lrr}
\toprule
Parameter & NEB & EB \\
\midrule
Magnetic stack thickness (nm) & 610 & 626 \\
Effective Young's modulus (GPa) & 124.1 & 136.8 \\
Curvature (mm$^{-1}$) & $-4.4$ & $-5.1$ \\
Neutral-axis position (nm) & $-124.40$ & $-95.20$ \\
Stress at bottom of magnetic stack (MPa) & 67 & 66 \\
Stress at top of magnetic stack (MPa) & 397 & 492 \\
Average tensile stress (MPa) & 232 & 279 \\
Saturation magnetization (A/m) & $1.252\times10^6$ & $1.086\times10^6$ \\
Magnetic anisotropy field (Oe) & 17 & 46 \\
$K_{\mathrm{me}}$ (J/m$^3$) & $2.4\times10^4$ & $2.9\times10^4$ \\
$K_{\mathrm{u}}$ / $K_{\mathrm{eff}}$ (J/m$^3$) & $1.06\times10^3$ & $2.48\times10^3$ \\
Ratio of magnetoelastic to magnetic anisotropy & 23 & 12 \\
\bottomrule
\end{tabular}
\end{center}

\subsection*{S5. Fitting Models For FMR And MBVD Analysis}\label{supporting-information-s5.-fitting-models-for-fmr-and-mbvd-analysis}

\textbf{FMR.} At each frequency, the dP/dH spectra were fitted to a
derivative Dysonian lineshape, a linear combination of symmetric
(absorptive) and antisymmetric (dispersive) Lorentzian derivatives to
extract the resonance field (H\textsubscript{res}) and peak-to-peak
linewidth (\ensuremath{\Delta}H). The fitting function is defined as:

\begin{equation*}
\resizebox{0.98\linewidth}{!}{$\displaystyle \frac{\mathrm{d}P}{\mathrm{d}H}=K_{\mathrm{sym}}\frac{4\Delta H(H-H_{\mathrm{res}})}{[4(H-H_{\mathrm{res}})^2+(\Delta H)^2]^2}+K_{\mathrm{asy}}\frac{(\Delta H)^2-4(H-H_{\mathrm{res}})^2}{[4(H-H_{\mathrm{res}})^2+(\Delta H)^2]^2}+mH+c$}
\end{equation*}

where \emph{K}\textsubscript{sym} and \emph{K}\textsubscript{asy} are
the weights of the symmetric and antisymmetric components, respectively,
and the linear terms account for non-resonant background drift. Magnetic
parameters were extracted by fitting the frequency dependence of
\emph{H}\textsubscript{res} to the Kittel equation. For the NEB stack,
the Kittel equation with only uniaxial anisotropy
\emph{H}\textsubscript{k,u} was used for fitting when the bias field H
is applied along the easy axis:

\begin{equation*}
f=\gamma[(H+H_{k,u})(H+H_{k,u}+4\pi M_s)]^{1/2}
\end{equation*}

where \emph{\ensuremath{\gamma}} is the gyromagnetic ratio, \emph{H}\textsubscript{k,u} is
the uniaxial anisotropy field, and 4\emph{\ensuremath{\pi}M\textsubscript{s}} is the
effective saturation magnetization. For the EB stack, in addition to
uniaxial anisotropy, the exchange bias from the adjacent MnIr layer
induces a unidirectional anisotropy \emph{H}\textsubscript{EB} along the
exchange bias direction. Bidirectional field sweeps were performed to
obtain the FMR curves when the bias magnetic field H is parallel to
\emph{H}\textsubscript{EB} (labelled \emph{H} \ensuremath{\parallel}
\emph{H}\textsubscript{EB}) and antiparallel to
\emph{H}\textsubscript{EB} (labelled \ensuremath{-}\emph{H} \ensuremath{\parallel}
\emph{H}\textsubscript{EB}). A joint two-branch Kittel model was applied
to simultaneously fit the bidirectional field sweeps. This model shared
\emph{\ensuremath{\gamma}}, \emph{H}\textsubscript{k,u}, and 4\emph{\ensuremath{\pi}M\textsubscript{s}}
across branches, while extracting a single exchange-bias field
(\emph{H}\textsubscript{EB}):

\begin{equation*}
f=\gamma[(|H|\pm H_{EB}+H_{k,u})(|H|\pm H_{EB}+H_{k,u}+4\pi M_s)]^{1/2}
\end{equation*}

where `+' sign was taken for \emph{H} \ensuremath{\parallel}\emph{H}\textsubscript{EB}, where
`\ensuremath{-}' sign was taken for \ensuremath{-}\emph{H} \ensuremath{\parallel}\emph{H}\textsubscript{EB}.

The intrinsic Gilbert damping parameter (\emph{\ensuremath{\alpha}}) and inhomogeneous
broadening (\ensuremath{\Delta}\emph{H}\textsubscript{0}) were extracted from the linear
dependence of \ensuremath{\Delta}\emph{H} on frequency:

\begin{equation*}
\Delta H=\Delta H_0+\frac{2\alpha}{\gamma}f
\end{equation*}

To ensure strict self-consistency between the dispersion and linewidth
analyses, the \emph{\ensuremath{\gamma}} value extracted from the corresponding Kittel fit
was substituted into the damping extraction.

\textbf{MBVD.} The MBVD model was used to fit the input impedance
magnitude by the non-linear least square method. The fitting MBVD
impedance is shown as follows.

\begin{equation*}
|Z_{11}|=\left|R_s+\left[\frac{1}{R_0+1/(j\omega C_0)}+\frac{1}{R_m+j\omega L_m+1/(j\omega C_m)}\right]^{-1}\right|
\end{equation*}

and with \emph{R}\textsubscript{0} \ensuremath{\to}0, this reduces to:

\begin{equation*}
|Z_{11}|=\left|R_s+\left[j\omega C_0+\frac{1}{R_m+j\omega L_m+1/(j\omega C_m)}\right]^{-1}\right|
\end{equation*}

The magnitude and phase of the fitted input impedance were compared with
the original measurement data to ensure the correct fitting of the data.
With MBVD fitting, the motional resistance \emph{R}\textsubscript{m},
motional inductance \emph{L}\textsubscript{m}, motional capacitance
\emph{C}\textsubscript{m}, static capacitance \emph{C}\textsubscript{0},
series resistance \emph{R}\textsubscript{s,} and an additional series
resistance \emph{R}\textsubscript{0} in the static-capacitance branch
can be obtained. The fitting results show that \emph{R}\textsubscript{0}
is negligibly small, indicating negligible series and contact resistance
in the static branch and justifying its omission from the simplified
model. Across all 52 fitted devices, the extracted
\emph{R}\textsubscript{0} values have a median below 0.001 \ensuremath{\Omega} and a
maximum of 0.026 \ensuremath{\Omega}, justifying the approximation
\emph{R}\textsubscript{0} \ensuremath{\to}0 used in the subsequent
\emph{k}\textsubscript{t}\textsuperscript{2}\textsubscript{\emph{,}eff},
\emph{Q}, and bandwidth (BW) calculations.

To evaluate the electromechanical resonance performance, the metric
parameters, including Series resonance frequency
\emph{f}\textsubscript{s}, parallel (antiresonance) frequency
\emph{f}\textsubscript{p}, effective electromechanical coupling
coefficient
\emph{k}\textsubscript{t}\textsuperscript{2}\textsubscript{\emph{,}eff},
mechanical quality factor \emph{Q}, and bandwidth BW, are calculated as
follows.

\begin{equation*}
\begin{gathered}
f_s=\frac{1}{2\pi\sqrt{L_mC_m}},\qquad f_p=\frac{1}{2\pi}\sqrt{\frac{1}{L_m}\left(\frac{1}{C_m}+\frac{1}{C_0}\right)}=f_s\sqrt{1+\frac{C_m}{C_0}}\\[2pt]
k_{\mathrm{t,eff}}^2=\frac{\pi^2}{8}\frac{f_p^2-f_s^2}{f_s^2}=\frac{\pi^2}{8}\frac{C_m}{C_0}\\[2pt]
Q=\frac{1}{R_m}\sqrt{\frac{L_m}{C_m}}=\frac{2\pi f_s L_m}{R_m}=\frac{1}{2\pi f_sR_mC_m},\qquad \mathrm{BW}=\frac{f_s}{Q}=\frac{R_m}{2\pi L_m}
\end{gathered}
\end{equation*}

\clearpage\begin{landscape}
\par\medskip
\noindent\begin{minipage}{\linewidth}
\centering
\textbf{Table S1.} Anchor-width summary of MBVD-derived parameters for exchange-biased (EB) magnetoelectric antennas.\par\smallskip
\small\setlength{\tabcolsep}{4pt}\renewcommand{\arraystretch}{1.16}
\begin{adjustbox}{max width=\linewidth}
\begin{tabular}{rrrrrrrrrrrr}
\toprule
\shortstack{Width\\($\mu$m)} & $n$ & \shortstack{$\overline{f_s}$\\(GHz)} & \shortstack{$\overline{f_p}$\\(GHz)} & \shortstack{$\overline{\mathrm{BW}}$\\(MHz)} & $\overline{Q}$ & \shortstack{$\overline{k_{\mathrm{t,eff}}^2}$\\(\%)} & \shortstack{Median $C_0$\\(pF)} & \shortstack{Median\\$C_m/C_0$} & \shortstack{Median RMSE\\(\%)} & \shortstack{Median RSE\\(\%)} & \shortstack{Median $R^2$\\(\%)} \\
\midrule
10 & 5 & 2.4762 & 2.5829 & 5.38 & 461.1 & 10.99 & 26.880 & 0.0943 & 10.18 & 0.99 & 99.38 \\
20 & 4 & 2.4486 & 2.5766 & 5.54 & 443.4 & 13.27 & 30.215 & 0.1085 & 7.91 & 0.84 & 99.79 \\
30 & 6 & 2.4317 & 2.5686 & 4.60 & 540.0 & 14.31 & 32.116 & 0.1191 & 6.38 & 0.96 & 99.90 \\
40 & 5 & 2.4163 & 2.5650 & 3.55 & 772.8 & 15.71 & 34.084 & 0.1264 & 4.25 & 0.76 & 99.96 \\
60 & 6 & 2.4086 & 2.5737 & 3.10 & 944.4 & 17.52 & 34.986 & 0.1312 & 7.48 & 1.44 & 99.91 \\
\bottomrule
\end{tabular}
\end{adjustbox}
\end{minipage}\par\medskip

\par\medskip
\noindent\begin{minipage}{\linewidth}
\centering
\textbf{Table S2.} Anchor-width summary of MBVD-derived parameters for non-exchange-biased (NEB) magnetoelectric antennas.\par\smallskip
\small\setlength{\tabcolsep}{4pt}\renewcommand{\arraystretch}{1.16}
\begin{adjustbox}{max width=\linewidth}
\begin{tabular}{rrrrrrrrrrrr}
\toprule
\shortstack{Width\\($\mu$m)} & $n$ & \shortstack{$\overline{f_s}$\\(GHz)} & \shortstack{$\overline{f_p}$\\(GHz)} & \shortstack{$\overline{\mathrm{BW}}$\\(MHz)} & $\overline{Q}$ & \shortstack{$\overline{k_{\mathrm{t,eff}}^2}$\\(\%)} & \shortstack{Median $C_0$\\(pF)} & \shortstack{Median\\$C_m/C_0$} & \shortstack{Median RMSE\\(\%)} & \shortstack{Median RSE\\(\%)} & \shortstack{Median $R^2$\\(\%)} \\
\midrule
10 & 6 & 2.5919 & 2.5943 & 6.19 & 423.4 & 0.23 & 1.259 & 0.0018 & 5.80 & 1.07 & 98.56 \\
20 & 6 & 2.5948 & 2.5994 & 6.67 & 392.3 & 0.44 & 2.018 & 0.0035 & 8.59 & 1.18 & 98.47 \\
30 & 7 & 2.5954 & 2.6028 & 5.78 & 456.2 & 0.70 & 3.043 & 0.0053 & 9.21 & 0.99 & 98.86 \\
40 & 5 & 2.5927 & 2.6027 & 5.97 & 442.7 & 0.95 & 3.889 & 0.0077 & 11.67 & 1.38 & 98.93 \\
60 & 2 & 2.6023 & 2.6162 & 5.97 & 436.0 & 1.32 & 5.076 & 0.0107 & 11.14 & 0.94 & 99.18 \\
\bottomrule
\end{tabular}
\end{adjustbox}
\end{minipage}\par\medskip

\end{landscape}

\end{document}